\documentclass[10pt,journal]{IEEEtran}
\usepackage[T1]{fontenc}
\usepackage{amsmath,amssymb,bm,mathtools}
\usepackage{amsthm}
\usepackage{graphicx}
\usepackage{placeins}
\usepackage{tikz}
\usetikzlibrary{arrows.meta,positioning,calc}
\usepackage[hidelinks]{hyperref}
\allowdisplaybreaks[4]
\allowdisplaybreaks

\newcommand{\R}{\mathbb R}
\newcommand{\C}{\mathbb C}
\newcommand{\E}{\mathbb E}
\newcommand{\CN}{\mathcal{CN}}
\newcommand{\HH}{\mathsf H}
\newcommand{\TT}{\mathsf T}
\newcommand{\Diag}{\operatorname{Diag}}

\newcommand{\sigm}{\operatorname{sigmoid}}
\newcommand{\vb}[1]{\bm{#1}}
\newcommand{\mb}[1]{\bm{#1}}

\hypersetup{pdftitle={Channel Recovery from Rich Scattering and High Mobility: Learning Geometry-Conditioned Propagation Priors},pdfauthor={},pdfsubject={Private manuscript draft}}
\title{Phases Shift, Geometry Persists: Learning Multipath Priors for High-Mobility Channel Recovery}
\author{Yumeng~Zhang,~\IEEEmembership{Member,~IEEE},
Jiajia~Guo,~\IEEEmembership{Member,~IEEE},
Wangqian~Chen,
Lunjie~Zhu,\\
Shi~Jin,~\IEEEmembership{Fellow,~IEEE},
and Jun~Zhang,~\IEEEmembership{Fellow,~IEEE}%
\thanks{This work was supported in part by the Hong Kong Research Grants Council (RGC) through the Areas of Excellence Scheme under Grant AoE/E-601/22-R and in part by the NSFC/RGC Collaborative Research Scheme under Grant CRS-HKUST603/22.}%
\thanks{Yumeng Zhang, Jiajia Guo, Wangqian Chen, Lunjie Zhu, and Jun Zhang are with the Department of Electronic and Computer Engineering, The Hong Kong University of Science and Technology, Hong Kong, China (e-mail: eeyzhang@ust.hk; eejiajiaguo@ust.hk; eewqianchen@ust.hk; lzhubb@connect.ust.hk; eejzhang@ust.hk).}%
\thanks{Shi Jin is with the National Mobile Communications Research Laboratory, Southeast University, Nanjing 210096, China (e-mail: jinshi@seu.edu.cn).}
}
\begin{document}
\raggedbottom
% Compact display and float spacing; preserve text, font sizes, and margins.
\setlength{\abovedisplayskip}{4pt plus 1pt minus 1pt}
\setlength{\belowdisplayskip}{4pt plus 1pt minus 1pt}
\setlength{\abovedisplayshortskip}{0pt plus 1pt}
\setlength{\belowdisplayshortskip}{4pt plus 1pt minus 1pt}
\setlength{\jot}{2pt}
\setlength{\textfloatsep}{10pt plus 2pt minus 2pt}
\setlength{\dbltextfloatsep}{10pt plus 2pt minus 2pt}
\setlength{\floatsep}{8pt plus 2pt minus 2pt}
\setlength{\dblfloatsep}{8pt plus 2pt minus 2pt}
\maketitle

\begin{abstract}
  In high-mobility wideband channels, multipath components with different Doppler shifts superpose at the receiver. As their relative phases evolve, the paths reinforce or cancel one another rapidly, making it difficult to predict the aggregate channel over long horizons, especially with sparse measurements. The multipaths' underlying scattering geometry, however,  persist across nearby user locations and provide a shared prior on their existence and fading laws, potentially reducing the pilot overhead needed for channel estimation (CE) and prediction (CP). 
   {Motivated by this observation, we propose {Geo}metry-guided {Bayes}ian {c}hannel {r}ecovery (GeoBayes-CR), a unified framework for CE and CP that learns location-dependent multipath priors, by using Gaussian primitives to represent potential scattering regions and their radio response. For CE, a hierarchical estimator combines the multi-path prior with current sparse pilots to recover the instantaneous complex channel. For CP, the same geometry and user motion support a learned Doppler references, refined  using pilot observations, which then defines a temporal covariance for prediction.} We evaluate the proposed GeoBayes-CR for CE and CP across a 350 km/h railway scenario, a 90 km/h urban vehicular scenario, and a real measured wideband channel.  GeoBayes-CR reduces the averaged normalized mean-square error (NMSE) of CE by at least 7.27 dB and 5.65 dB in the railway and urban scenarios, respectively, and achieves the lowest mean prediction NMSE for CP against classical and learning-based prediction baselines. The proposed framework also generalizes across diverse pilot patterns and prediction horizons, persistently outperforming all competing baselines without re-training.
\end{abstract}

\begin{IEEEkeywords}
Channel recovery, OFDM, Gaussian primitives, hierarchical Bayesian inference, structured temporal covariance.
\end{IEEEkeywords}

\section{Introduction}
\label{sec:intro}
Ensuring reliable wireless connectivity in high-mobility scenarios remains a major challenge, particularly on high-speed railways (HSRs) ~\cite{guo2020aifeedback}. Commercial Long Term Evolution measurements on the Beijing-Shanghai HSR reported $40.1\%$-$47.5\%$ lower average Transmission Control Protocol goodput for long-lived downloads at $350\,\mathrm{km/h}$ than at $300\,\mathrm{km/h}$~\cite{xu2020hsr}. In France, Arcep's 2026 audit reported that $67\%$-$79\%$ of web pages loaded in under five seconds on French high-speed trains, depending on the operator~\cite{arcep2026qos}. As a reason, rapid channel variations make accurate and timely channel state information (CSI) acquisition a key bottleneck for reliable transmission \cite{guo2020aifeedback,cheng2025llmotfs}. For channel recovery, two complementary difficulties arise: sparse pilots provide limited information for estimating channels formed by unresolved propagated paths, while rapid channel aging complicates the prediction of their subsequent superposition~\cite{zhou2025,wu2021}. 

For channel estimation (CE) from sparse measurements, existing compressed sensing methods exploit the sparsity in channel's delay and beam domains~\cite{prasad2014,srivastava2021,tropp2007omp,rangan2019vamp}. Beyond sparsity itself, Zhang \emph{et al.} employ a two-dimensional Markov random field to capture the clustered sparsity support of active antenna-delay coefficients~\cite{zhang2026xlmimo}, and Zheng \emph{et al.} further exploit location-dependent covariance prior from radio maps~\cite{11059284}. 
For channel prediction (CP), the challenge extends beyond recovering sparse support to capturing the temporal evolution of the channel coefficients. Multiple paths with distinct Doppler shifts may contribute to the same delay-beam bin~\cite{yin2020}, while off-grid paths spread energy across neighbouring bins~\cite{wu2021}. Consequently, even when the dominant support remains largely unchanged, the coherent superposition of unresolved paths with distinct Doppler shifts can produce temporal variations that are difficult to capture with low-order linear predictors, including those based on autoregressive (AR) models or Prony's method~\cite{yin2020,wu2021}.

To better capture the underlying multipath sparsity and distinguish these superposed components, existing studies employ off-grid refinement or explicit multipath parameter estimation, together with Doppler modeling to predict their phase evolution. Zhu \emph{et al.} iteratively refine the off-grid parameters in a delay-angle-Doppler representation while using message passing to infer the associated sparse coefficients from frequency-hopped pilots~\cite{zhu2025jcep}. To account for temporal non-stationarity, Hou \emph{et al.} use a tensor-structured angle-delay-Doppler representation, modeling intra-frame phase evolution through Doppler components and inter-frame changes in support and latent coefficients through Markov and AR processes, respectively~\cite{hou2026}. In contrast, Wan and Liu use multiband multiple signal classification to estimate path delays and angles, followed by expectation-maximization-based channel tracking~\cite{wan2024}. However, tracking changes in the active paths in those parametric models involves repeated support inference or iterative refinement of path parameters from pilot observations per individual link, which can be computationally demanding~\cite{wan2024,11550408}. Although the active paths may change with user equipment (UE) motion, links at nearby UE locations may share common scatterers. Their geometry provides a reusable structure for updating candidate path delays, angles, and motion-induced Doppler shifts as the UE moves, potentially reducing the need for repeated parameter searches from pilot observations.

Advances in spatial learning offer  opportunities to exploit propagation structure shared across UE locations. One direction learns implicit neural mappings from visual or spatial observations to propagation attributes. Kim \emph{et al.} combine images and pilot measurements in a large multimodal model to identify active scatterers and predict their reflection points for a given UE position~\cite{kim2025lmm}. Another direction, drawing on advances from three-dimensional (3D) reconstruction in computer vision,  constructs explicit 3D scene representations and renders radio field characteristics from them, particularly 3D Gaussian splatting (GS)~\cite{kerbl2023,zhang20263d}. RF-3DGS renders directional spectra and path attributes~\cite{zhang2026rf3dgs}, while PC-TGS incorporates point-cloud geometry to extrapolate angular power spectra~\cite{xue2026pctgs}. WRF-GS+ further demonstrates complex CSI prediction between a fixed pair of subbands~\cite{wen2026}. However, extending these rendering-based methods to instantaneous wideband channel recovery under varying pilot and system configurations remains nontrivial. Under high mobility, a further challenge is to exploit shared geometry to characterize the distinct temporal dynamics of unresolved propagation components and predict the evolution of their coherent superposition.

Existing learning-based CP methods generally model channel evolution without an explicit scattering representation shared across UE locations. Attention-based continuous-time models learn hidden features or latent dynamics directly from CSIs ~\cite{jiang2022transformer,zhou2025,sang2025dualband,sang2026continuous}, or using multimodal predictors incorporating environmental features~\cite{gharsallah2025multimodal}. Their hidden variables are not explicitly associated with scatterers or propagation parameters, limiting physical interpretation. Diffusion models generate future CSI conditioned on channel history, with accuracy depending on its length and quality~\cite{sattari2026diffusion}.  Electromagnetic kernels provide physically structured covariance models fitted to pilots, but requires substantial effort extension to wideband recovery~\cite{li2026}.  {\cite{geogsce} learns a geometry-conditioned delay-beam power prior for wideband recovery, but is scene-level fixed with persistence line-of-sight (LoS) assumption, implicit Non-LoS (NLoS) modelling, and a scalar temporal predictor that is difficult to capture coherent multipath superposition over long prediction horizons.}  To connect shared scattering geometry with instantaneous recovery and temporal prediction, we propose \textit{GeoBayes-CR}, a \underline{Geo}metry-guided \underline{Bayes}ian \underline{c}hannel \underline{r}ecovery framework, which learns multipath priors from geometric information with pilot adaptability, but without requiring noise-free CSI or path-resolved labels. For CE, GeoBayes-CR renders a location-dependent non-coherent delay-beam power prior and adapts it to the current pilots through hierarchical Bayesian inference. For CP, the same representation relates UE motion to path-specific Doppler shifts, providing geometric references that help constrain phase-wrapping ambiguities between sparse anchors. After RF refinement, these Doppler shifts and the rendered component powers define the temporal covariance for prediction. Our main contributions are summarized below.
\begin{itemize}
\item \emph{Learning shared multipath priors from geometry information.}
We introduce a novel geometry-guided scene representation for wireless propagation, initialized from scene meshes and refined using RF measurements if available. The learned representation renders a shared multipath prior that is governed primarily by geometry, hence learning-friendly and informative for both CE and CP. Specifically, we use Gaussian primitives to represent candidate scattering regions and their radio responses. Alongside the LoS model, these primitives explicitly represent single-bounce (1B) NLoS paths and approximate the collective contribution of dominant multi-bounce paths, balancing informativeness and computational efficiency. Then, we sum the power of individual paths in the delay-beam domain to render a non-coherent power pattern. The pattern is hence insensitive to the instantaneous channel fluctuation caused by phase difference of paths, and can remain stable across nearby UE locations even as their instantaneous channels fluctuate, providing a stable structure to learn from indirect RF observations.

\item \emph{A hierarchical channel prior with pilot adaptation for CE.}
We develop a hierarchical CE model that combines the learned multipath priors with Bayesian inference from current sparse pilots, to adapt to each channel realization. \textit{First}, to account for differences between the learned non-coherent delay-beam power pattern and the instantaneous coherent power pattern, we use the pilots to update the posterior distribution of each receive beam's power scale. \textit{Second}, we use the same pilots to update the posterior probability of LoS presence, which often dominates the received power given presence, yet whose geometry-informed prior may miss its suddern appearance or loss.  Using the learned multipath prior, the receiver performs hierarchical Bayesian inference once per pilot packet. This yields a realization-specific estimate of the full-band channel frequency response (CFR) without the repeated coefficient updates used in iterative sparse recovery.

\item \emph{Geometry- and RF-informed CP.}
We develop a temporal covariance model that combines learned multipath priors with RF-refined Doppler shifts for CP under high mobility.
The priors provide the geometry of each modeled path, which we combine with UE motion to obtain a Doppler reference for its phase evolution.
A lightweight shared network refines these references using channel estimates and their uncertainties from two consecutive pilot packets.
At each prediction lag, the power-weighted sum of the refined Doppler phase rotations defines the temporal covariance used to predict the coherent superposition of unresolved paths. This allows the same trained predictor to accommodate different prediction horizons without recursive extrapolation.
\end{itemize}

 {\textit{Evaluation:} We evaluated our proposed GeoBayes-CR on both synthetic datasets and a real measurement dataset. Specifically, we evaluate CE and CP on two ray-tracing (RT) datasets representing real-world scenes: the Guangshen HSR at around 350~km/h (Shenzhen, China) and an urban vehicular scenario in Denver at around  90~km/h~\cite{alkhateeb2019deepmimo}, simulated using Sionna RT and Wireless InSite, respectively. We further validate CE on the real-collected \emph{dichasus dc01} (dc01) wideband dataset using the University of Stuttgart's distributed channel sounder~\cite{euchner2023dichasusdcxx}. We benchmark CE against both compressed sensing and learning-based estimators. }%Where reference propagation information is available, we analyze the recovered propagation paths and their correspondence to the scene geometry. We also demonstrate GeoBayes-CR's adaptability to different pilot patterns and prediction horizons without retraining.

%\textit{Organization:}  The remainder of this paper is organized as follows.
% Section~\ref{sec:signal} introduces the wideband orthogonal frequency-division multiplexing (OFDM) system model, formulates the CE and CP problems, and motivates learning the non-coherent delay-beam power pattern.
% Section~\ref{sec:method} presents the shared geometry-guided scene representation, the hierarchical channel prior for CE, and the geometry- and RF-informed approach to CP. It also describes the procedures for offline learning and online inference.
% Section~\ref{sec:results} evaluates the proposed GeoBayes-CR framework on two ray-traced high-mobility datasets and one dataset of real-world wideband channel measurements.
% Section~\ref{sec:cons} concludes the paper.

\textit{Notation:} Bold lowercase and uppercase symbols denote vectors and matrices. Superscripts $\TT$ and $\HH$ denote transpose and conjugate transpose.  For $s\in\{0,1\}$, $\operatorname{Bern}(s;\pi)=\pi^s(1-\pi)^{1-s}$ denotes the Bernoulli probability mass function with success probability $\pi$. The operators $\operatorname{vec}(\cdot)$ and $\otimes$ denote column-wise vectorization and the Kronecker product. The Kronecker delta $\delta_{ij}$ equals one if $i=j$ and zero otherwise.

\section{System and Signal Model}
\label{sec:signal}
This section establishes the signal model for wideband CE and CP under high mobility, which motivates learning a shared multipath prior. Section~\ref{sec:signal}-A describes the uplink orthogonal frequency-division multiplexing (OFDM) system, the full-band, full-array CFR, and the sparse pilot observations.
Section~\ref{sec:multipath_delay_beam} introduces the multipath representation and motivates learning the non-coherent delay-beam power pattern. Section~\ref{sec:signal}-C formulates the tasks of CE and CP, and identifies the three challenges to be addressed in Section~\ref{sec:method}.

\subsection{System and Radio Measurement Model}
\begin{figure}[!tbp]
\centering
\includegraphics[width=\columnwidth]{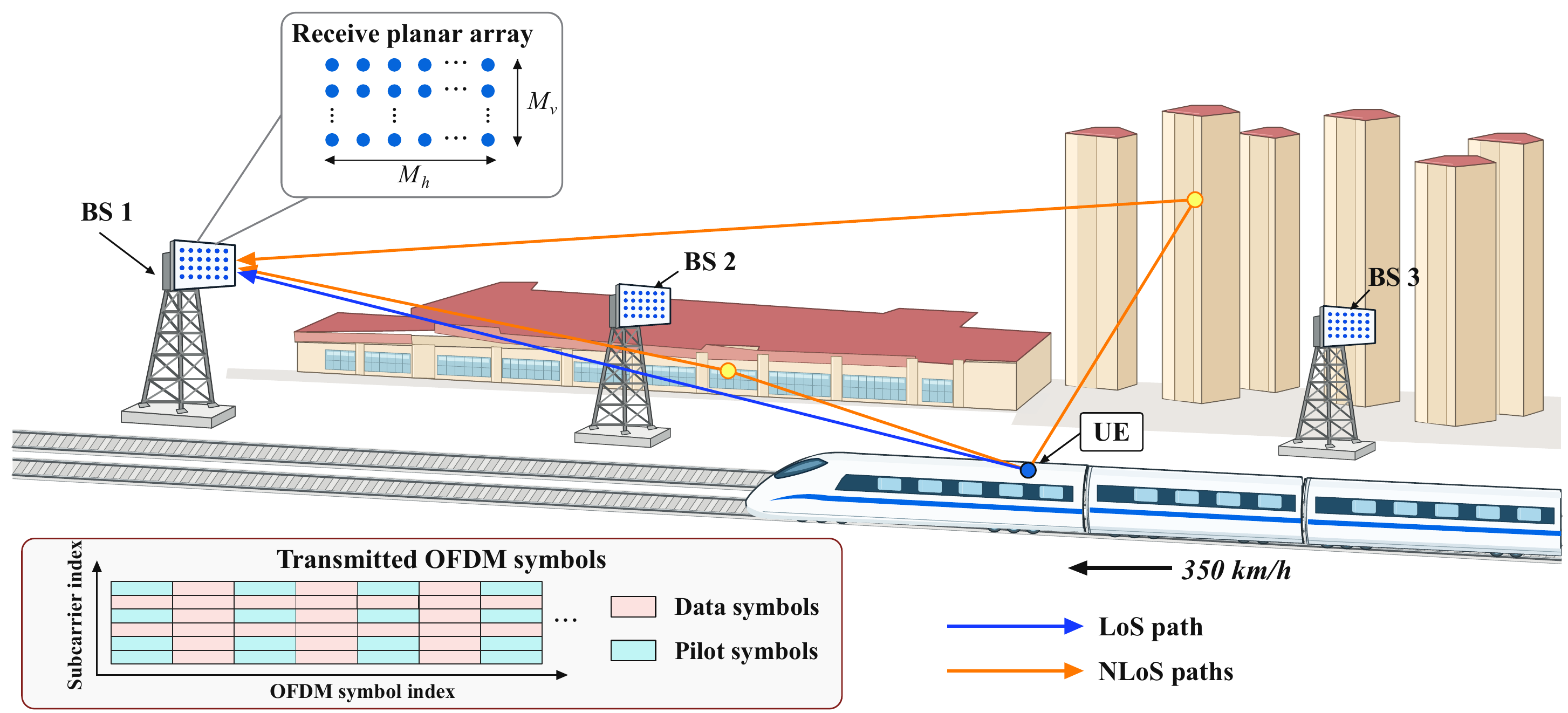}
\caption{Illustration of the HSR system and the pilot patterns.}
\label{fig:system_model}
\end{figure}

We consider uplink CE and CP for moving single-antenna UEs using sparse pilot observations. As illustrated in Fig.~\ref{fig:system_model}, each UE communicates with a BS using OFDM signals with $N$ subcarriers, with subcarrier spacing $\Delta f$. The BS employs an $M_{\rm h}\times M_{\rm v}$ uniform planar array (UPA), comprising $M=M_{\rm h}M_{\rm v}$ antenna elements.

We adopt a 14-symbol OFDM slot structure consistent with the fifth-generation New Radio (5G NR) practice. Pilots are transmitted every $T$ OFDM symbols over a fixed sparse subset of subcarriers $\mathcal N_{\rm p}\subset\{0,\ldots,N-1\}$, with $N_{\rm p}=|\mathcal N_{\rm p}|\ll N$. We call each channel recovery cycle a link and index it by $\ell\in\{1,\ldots,L\}$ within each scene. The UE location $\vb u_\ell$ and velocity $\vb v_\ell$ are treated as constant over the cycle. The pilot-bearing symbol at $t=0$ provides the channel anchor for the prediction of the remaining channels at $t=1,\ldots,T-1$.

Let $\mb H^t_{\ell}\in\C^{N\times M}$ denote the antenna-domain CFR of link $\ell$ at symbol $t$. After removing the unit pilots, the received pilotsignal at $t=0$ is given  by
\begin{equation}
 \mb Y^0_{\ell}=\sqrt{P^{\rm tr}}\mb S_{\rm p}\mb H^0_{\ell}+\mb W^0_{\ell}\in\C^{N_{\rm p}\times M},
 \label{eq:pilot}
\end{equation}
where $P^{\rm tr}$ is the transmit power per pilot and $\mb S_{\rm p}\in\{0,1\}^{N_{\rm p}\times N}$ selects the pilot subcarriers. $\mb W^0_{\ell}$ is the additive white Gaussian noise (AWGN), whose entries are independent and identically distributed as $\CN(0,\sigma_\ell^2)$ with $\sigma_\ell^2$ being noise variance.

The corresponding channel impulse response (CIR) in the delay-beam domain typically features significant sparsity and is written as 
\begin{equation}
 \mb X^0_{\ell}=\mb F_N^{\HH}\mb H^0_{\ell}\mb U_\ell\in\C^{N\times M},
 \label{eq:full_transform}
\end{equation}
where $\mb F_N$ is the unitary $N$-point discrete Fourier transform (DFT) matrix that transfers the channel from the frequency domain to the delay domain and $\mb U_\ell=\mb F_{M_{\rm h}}\otimes\mb F_{M_{\rm v}}$ is the UPA's unitary spatial transformation from antenna domain to the beam angular domain.

Let $\vb x^0_{\ell b}=[\mb X^0_{\ell}]_{:,b}\in\C^N$ denote the CIR on receive beam $b$, with $b=0,\ldots,M-1$. Its pilot observation satisfies
\begin{equation}
 \vb y^0_{\ell b}\triangleq[\mb Y^0_{\ell}\mb U_\ell]_{:,b}=\mb A\vb x^0_{\ell b}+\vb w^0_{\ell b},
 \label{eq:beam_observation}
\end{equation}
where $\mb A \triangleq\sqrt{P^{\rm tr}}\mb S_{\rm p}\mb F_N \in\C^{N_{\rm p}\times N}$ is the sensing matrix, and $\vb w^0_{\ell b}=[\mb W^0_{\ell}\mb U_\ell]_{:,b}$ is the transformed AWGN.

\subsection{Multipath Representation and Non-coherent Delay-Beam Power Pattern}
\label{sec:multipath_delay_beam}

\begin{figure*}[!tp]
\centering
\begin{minipage}[t]{.40\textwidth}
  \centering
  \includegraphics[width=\linewidth]{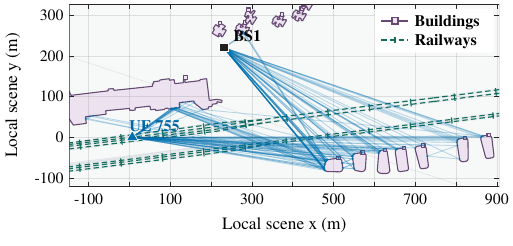}
  \vspace{-6pt}\par{\footnotesize (a) Link 755: 60 stored NLoS paths}
\end{minipage}\hspace{0.03\textwidth}%
\begin{minipage}[t]{.40\textwidth}
  \centering
  \includegraphics[width=\linewidth]{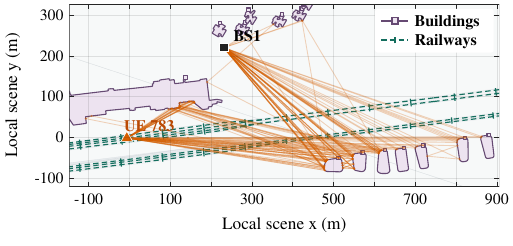}
  \vspace{-6pt}\par{\footnotesize (b) Link 783: 64 stored NLoS paths}
\end{minipage}
\caption{Illumination of the multipath propagation structure at two links (i.e., UE locations) along the same  HSR trajectory that are 13.6 m apart, where they share most of the scatterings, providing a similarly non-coherent delay-beam power pattern as shown in Fig. \ref{fig:challenge_power}. Both links exhibit rich NLoS scattering.}
\label{fig:challenge_shared_point}
\end{figure*}

The uplink channel on link $\ell$, physically, is a superposition of the direct LoS path, when present, and NLoS paths involving one or more scattering interactions.
Let $\mathcal P_\ell^{(\nu)}$ denote the set of NLoS paths with $\nu$ scattering interactions, where $\nu\in\{1,\ldots,\nu_{\max}\}$, and let $\mathcal P_\ell=\{\mathrm L\}\cup\bigcup_{\nu=1}^{\nu_{\max}}\mathcal P_\ell^{(\nu)}$ index all path contributions. 
Each path is characterized by its propagation delay, arrival direction at the BS, and complex path coefficient. Denote by $\mb H_{\ell p}^0$ the CFR contribution from path component $p$ of link $l$, the CFR in~Eq.~\eqref{eq:pilot} is then $\mb H_\ell^0=\sum_{p\in\mathcal P_\ell}\mb H_{\ell p}^0$, with 
\begin{equation}
 \mb H_{\ell p}^0 =
 \begin{cases}
  \alpha_\ell^{\rm L}\,\vb f(\tau_\ell^{\rm L})\,
  \vb a_{\rm BS}(\vb d_\ell^{\rm L})^{\TT},
  & p=\mathrm L,\\[2pt]
  \alpha_{\ell p}\,\vb f(\tau_{\ell p})\,
  \vb a_{\rm BS}(\vb d_{\ell p}^{\rm BS})^{\TT},
  & p\in\mathcal P_\ell^{(\nu)}.
 \end{cases}
 \label{eq:pathwise_cfr}
\end{equation}
Here, $\vb f(\tau)\in\C^N$ denotes the frequency-response vector of a path with propagation delay $\tau$, with entries $[\vb f(\tau)]_k=N^{-1/2}e^{-\mathrm j2\pi k\Delta f\tau}$ for $k=0,\ldots,N-1$.
The antenna response (i.e., steering vector) of a path arriving at the BS from direction $\vb d$ is $\vb a_{\rm BS}(\vb d)=\vb a_{\rm h}(\vb d)\otimes\vb a_{\rm v}(\vb d)\in\C^M$.
For LoS propagation, $\vb d_\ell^{\rm L}$ points from the BS toward the UE, while for an NLoS path, $\vb d_{\ell p}^{\rm BS}$ points from the BS toward the final scattering point.
The complex path coefficients $\alpha_\ell^{\rm L}$ and $\alpha_{\ell p}$ capture propagation effects, including path attenuation, phase rotation, antenna gains, and, for NLoS paths, scattering losses. 

Applying the inverse DFT across subcarriers and the beam transform across antennas, as in~Eq.~\eqref{eq:full_transform}, maps each $\mb H_{\ell p}^0$ to its delay-beam contribution $\mb X_{\ell p}^0$. The overall CIR is then given by summing these contributions as follows
\begin{equation}
 \mb X_\ell^0
 =\sum_{p\in\mathcal P_\ell}\mb X_{\ell p}^0
 =\sum_{p\in\mathcal P_\ell}\mb F_N^{\HH}\mb H_{\ell p}^0\mb U_\ell.
 \label{eq:pathwise_delay_beam}
\end{equation}
Herein, the $n$-th row of $\mb X_\ell^0$ is the superposed multipath response across receive beams at delay $n/(N\Delta f)$, while its $b$-th column represents the delay-domain response for receive beam $b$. Paths with off-grid delays or angles therefore spread their energy across neighboring delay-beam bins.

Building on Eq.\eqref{eq:pathwise_delay_beam}, the non-coherent power is given by summing the individual path powers, whereas the coherent power is given by summing the complex contributions per entry of the joint CIR  before taking the squared magnitude. They are respectively given by
\begin{subequations}\label{eq:nc_vs_coh}
\begin{align}
 Q_\ell^{\rm nc}[n,b]
 &= \sum_{p\in\mathcal P_\ell}|\mb [X_{\ell p}^0]_{n,b}|^2,
 \label{eq:non-coherent_power}\\
 Q_\ell^{\rm coh}[n,b]
 &=|\sum_{p\in\mathcal P_\ell}\mb [X_{\ell p}^0]_{n,b}|^2= Q_\ell^{\rm nc}[n,b]+Q_\ell^{\rm cro}[n,b],
 \label{eq:coherent_power}
\end{align}
\end{subequations}
where $Q_\ell^{\rm cro}[n,b]
=2\operatorname{Re}\!\sum_{p<p'}
[\mb X_{\ell p}^0]_{n,b}
[\mb X_{\ell p'}^0]_{n,b}^{*}$
is the cross term, which depends on the relative phases of paths contributing to the same delay-beam bin. As the UE moves, even subwavelength displacements can alter these relative phases and shift the superposition from constructive to destructive interference. The noncoherent power pattern, however, is insensitive to relative path phases and can remain relatively stable across nearby UE locations despite fluctuations in the instantaneous coherent power. This distinction is illustrated in Figs.~\ref{fig:challenge_shared_point} and~\ref{fig:challenge_power}, as discussed further in Subsection~\ref{sec:problem_formulation}.

\subsection{Problem Formulation}
\label{sec:problem_formulation}
Our objective is to recover the full-band CFR, or equivalently the full-band CIR following Eq. \ref{eq:full_transform}, from sparse measurements at the current pilot symbol, and predict its evolution over subsequent non-pilot symbols. Let $\mathcal Y_\ell^{<0}$ denote the previously received pilot observations at link $\ell$. The CE and CP tasks are formulated as
\begin{subequations}\label{eq:reconstruction_task}
\begin{align}
 \widehat{\mb X}_\ell^0 &= \mathcal F^{\rm CE}_{\vb\theta}(\mb Y_\ell^0;\vb u_\ell), \label{eq:ce_task}\\
 \widehat{\mb X}_\ell^t &= \mathcal F^{\rm CP}_{\vb\theta}(\widehat{\mb X}_\ell^0,\mathcal Y_\ell^{<0};\vb u_\ell,\vb v_\ell,t), t=1,\ldots,T-1,\label{eq:cp_task}
\end{align}
\end{subequations}
where $\vb\theta$ collects the model parameters to be learned.

\begin{figure}[!tbp]
\centering
\includegraphics[width=0.98\columnwidth]{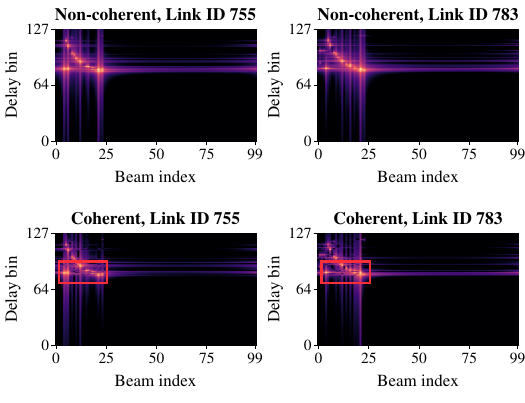}
\caption{The non-coherent (top, $Q_\ell^{\rm nc}$) and coherent (bottom, $Q_\ell^{\rm coh}$) delay-beam power for the two HSR links in Fig.~\ref{fig:challenge_shared_point}. The cosine similarity of $Q_\ell^{\rm nc}$ (top) reaches $0.83$, whereas the cosine similarity of $Q_\ell^{\rm coh}$ (bottom) is  $0.33$. }
\label{fig:challenge_power}
\end{figure}

Analysis on the Sionna RT simulations of the Guangshen HSR inspires our subsequent solution to the problem in Eq.~\eqref{eq:reconstruction_task}. As shown in Fig.~\ref{fig:challenge_shared_point}, two links separated by approximately 13.6~m largely interact with the same scattering structure despite exhibiting distinct instantaneous channels. Their corresponding delay-beam power patterns, as shown in Fig.~\ref{fig:challenge_power}, further show that the non-coherent sum of path powers (top) exhibits much greater similarity across locations than the coherent instantaneous channel power (bottom), whose dominant peaks vary in both magnitude and position. However, realizing this idea for CE and CP involves three key challenges:
\begin{itemize}
    \item \textit{Inferring the stable shared propagation structure from indirect RF observations.}
    Although the noncoherent delay-beam power pattern can provide a relatively stable and informative prior, RF measurements contain coherently superposed path responses.  This makes the underlying scattering structure difficult to infer or supervise directly.

    \item \textit{Adapting shared propagation structure to individual channel realizations.}
    Shared propagation structure alone cannot determine the instantaneous complex channel of a particular link. The representation must account for realization-dependent uncertainty and allow the receiver to adapt its estimate given sparse pilots.

    \item \textit{Predicting channel evolution from aggregate channel anchors.}
A channel anchor may contain unresolved propagation components with distinct Doppler shifts, whose individual dynamics cannot be uniquely inferred from their instantaneous superposition. Under high mobility, large Doppler-induced phase rotations between sparsely sampled anchors can further introduce phase-wrapping ambiguities. The challenge is therefore to exploit the learned propagation structure and UE motion to constrain component-specific dynamics and predict the evolution of their coherent superposition.
\end{itemize}

\section{Methodology of the Proposed GeoBayes-CR}
\label{sec:method}
GeoBayes-CR addresses the three challenges identified in Section~\ref{sec:signal} with a shared propagation representation and two subsequent CE and CP modules. Section~\ref{sec:geometry_power_rendering1} introduces the shared scene representation, which renders the location-dependent non-coherent delay-beam power statistics that provides an informative yet flexible prior for both tasks. Section~\ref{sec:pilot_conditioning} develops the CE estimator that combines this prior with sparse pilots through hierarchical posterior inference, enabling adaptation to individual channel realizations. Section~\ref{sec:structured_temporal_covariance} uses propagation geometry and UE motion to obtain path-wise Doppler predictions, which forms the temporal covariance for CP. Finally, Section~\ref{sec:offline_learning} describes the offline learning procedure and deployment.
\begin{figure*}[!tp]
  \centering
  \includegraphics[width=.9\textwidth]{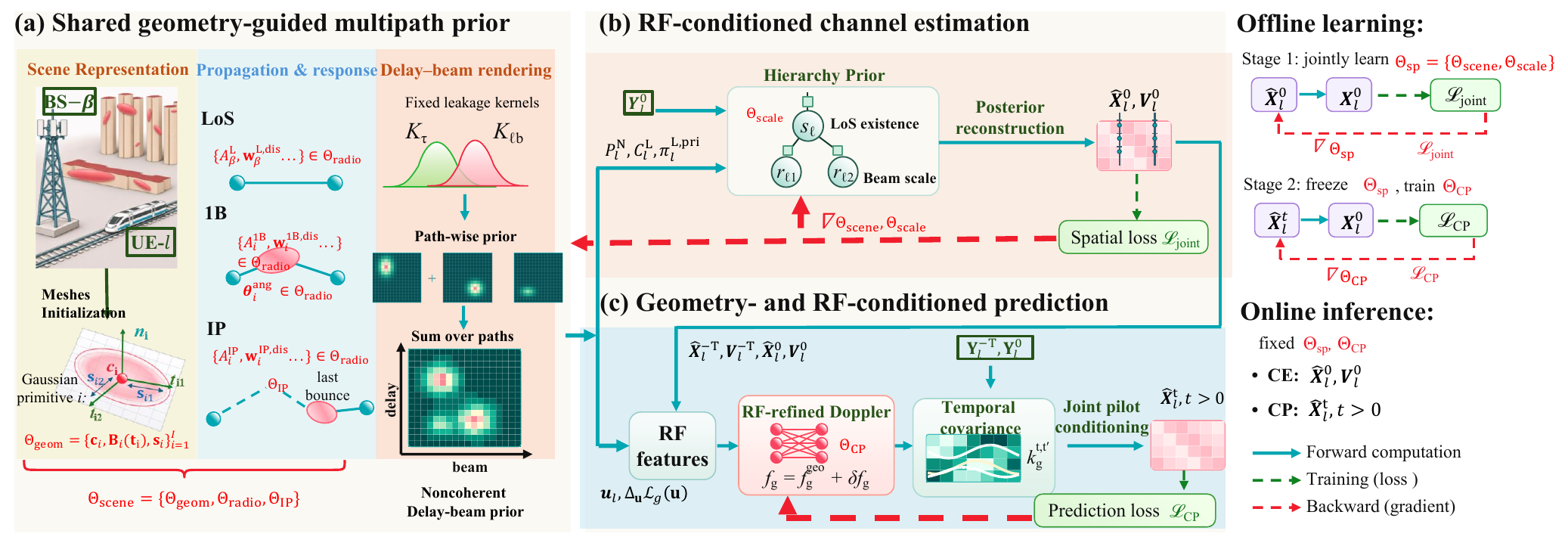}
  \caption{Pipeline of the proposed GeoBayes-CR framework. The left module learns a geometry-guided multipath prior, which supports CE through Bayesian updates conditioned on pilot observations (top right) and long-horizon CP through Doppler refinement (bottom right).}
  \label{fig:method_pipeline}
  \end{figure*}
\subsection{Shared Geometry-Guided Propagation Representation}
\label{sec:geometry_power_rendering1}
To address Challenge~1 in Section~\ref{sec:problem_formulation}, GeoBayes-CR represents potential scattering regions using Gaussian primitives, shared across the 3D scene, and renders a noncoherent delay-beam power prior $\mb P_\ell^{\rm pri}$ at UE location $\vb u_\ell$. This subsection describes the scene representation, rendering procedure, and learnable parameters. The corresponding training objectives, combined with CE and CP, are presented in Section~\ref{sec:offline_learning}.

\subsubsection{Shared scattering geometry and propagation routes}
We represent the scene using $I$ Gaussian primitives, each associated with a potential scattering or reflection region. Initialized from available scene meshes, primitive $i$ is characterized by: (i) its center $\vb c_i\in\R^3$; (ii) an orthonormal tangent basis $\mb B_i=[\vb t_{i1},\vb t_{i2}]\in\R^{3\times2}$, whose unit normal $\vb n_i=\vb t_{i1}\times\vb t_{i2}$ specifies the local surface orientation for the angular response; (iii) coverage scales $\vb a_i=[a_{i1},a_{i2}]^{\TT}\in\R_+^2$, which define the finite elliptical surface patch used to compute the initial geometric visibility; and (iv) scattering widths $\vb s_i=[s_{i1},s_{i2}]^{\TT}\in\R_+^2$, which control the spatial spread of the scattering integration density.\footnote{Each Gaussian primitive's scattering integral is approximated using four nodes per primitive in our simulations. Their distinct locations provide multiple incidence and departure directions, enhancing angular expressiveness for spatially extended primitives, including their IP branches. The nodes share the primitive's center, tangent basis, and scattering widths, as well as the response parameters within each branch, while their propagation responses are evaluated individually.}   Specifically, let $\vb z=[z_1,z_2]^{\TT}\in\R^2$ denote local coordinates in the tangent plane centered at $\vb c_i$. The corresponding scattering location and normalized integration density are given by
\begin{subequations}
\label{eq:surface_density}
\begin{align}
\vb q_i(\vb z)
&=\vb c_i+\mb B_i\vb z,
\label{eq:scattering_location}\\
g_i(\vb z)
&=\mathcal N\!\left(
\vb z;\vb 0,\Diag(s_{i1}^2,s_{i2}^2)
\right), 
\label{eq:integration_density}
\end{align}
\end{subequations}
where $g_i(\vb z)$ is the density weight of the scattering contributions at $\vb q_i(\vb z)$ across the tangent plane.

In addition to LoS propagation, we consider two types of NLoS propagation associated with each Gaussian primitive: 1B and implicit (IP) multi-bounce propagation.

For a 1B NLoS path through $\vb q_i(\vb z)$, the propagation delay and local incident and outgoing directions are, respectively,
\begin{subequations}
\label{eq:single_bounce_route}
\begin{align}
\tau_{\ell i}^{\rm 1B}(\vb z)&=\frac{\|\vb u_\ell-\vb q_i(\vb z)\|+\|\vb r_\ell^{\rm BS}-\vb q_i(\vb z)\|}{c_0},
\label{eq:single_bounce_delay}\\
\vb d_{\ell i}^{\rm 1B,in}(\vb z)&=\frac{\vb u_\ell-\vb q_i(\vb z)}{\|\vb u_\ell-\vb q_i(\vb z)\|},~
\vb d_{\ell i}^{\rm out}(\vb z)=\frac{\vb r_\ell^{\rm BS}-\vb q_i(\vb z)}{\|\vb r_\ell^{\rm BS}-\vb q_i(\vb z)\|},
\label{eq:single_bounce_out}
\end{align}
\end{subequations}
where $c_0$ is the speed of light and $\vb r_\ell^{\rm BS}$ denotes the BS position.

For IP NLoS propagation, multi-bounce propagation may dominate in parts of the scene, yet individual intermediate interactions are difficult to infer even from dense RF measurements. We thereby model the last bounce explicitly and summarize the preceding interactions by an excess delay and an effective incident direction. For an IP branch of primitive $i$, the delay and incident direction are modelled as
\begin{subequations}
\label{eq:route}
\begin{align}
\tau_{\ell i}^{\rm IP}(\vb z)&=\tau_{\ell i}^{\rm 1B}(\vb z)+\Delta\tau_{\ell i}^{\rm IP},
\label{eq:implicit_delay}\\
\vb d_{\ell i}^{\rm IP,in}(\vb z)&=\mb R_{\ell i}^{\rm IP}\vb d_{\ell i}^{\rm 1B,in}(\vb z),
\label{eq:implicit_in}
\end{align}
\end{subequations}
where $\Delta\tau_{\ell i}^{\rm IP}\ge0$ and $\mb R_{\ell i}^{\rm IP}$ denote the learned excess delay and incident rotation matrix, respectively. Their modelling and parameterizations are detailed in Appendix~\ref{sec:rendering_parameterization_IP_para}, and whose corresponding coefficients for all IP branches of primitive $i$ are collected in $\vb\theta_i^{{\rm IP},\tau}$ and $\vb\theta_i^{{\rm IP},{\rm rot}}$, respectively. The shared final scattering location gives each IP branch the same BS arrival direction as its corresponding 1B branch.

The LoS path is similarly characterized by propagation delay $\tau_\ell^{\rm L}=\|\vb u_\ell-\vb r_\ell^{\rm BS}\|/c_0$ and BS-side arrival direction $\vb d_\ell^{\rm L}$. 

Finally, we collect all of the Gaussian primitives' geometry parameters as $\Theta_{\rm geom}=\{\vb c_i,\mb B_i,\vb s_i\}_{i=1}^{I}$ and the IP model parameters as $\Theta_{\rm IP}=\{\vb\theta_i^{{\rm IP},\tau},\vb\theta_i^{{\rm IP},{\rm rot}}\}_{i=1}^{I}$.

\subsubsection{Geometry-conditioned radio power}
For each propagation type $q\in\mathcal Q=\{\mathrm{L},\mathrm{1B},\mathrm{IP}\}$, we parameterize their propagation attenuation using geometry and material responses shared across links. For the 1B NLoS branch, the effective power is
\begin{equation}
 \begin{aligned}
 \omega_{\ell i}^{\rm 1B}(\vb z)
 &=\underbrace{C_{\beta}A_i^{\rm 1B}}_{\text{reference scale}}
   \;\underbrace{
   L_{\ell i}^{\rm 1B}\!\left(
     \bar d_{\ell i}^{{\rm 1B},{\rm in}},
     \bar d_{\ell i}^{\rm out}
   \right)
   e^{f_{\ell i}^{{\rm 1B},{\rm dist}}}
   }_{\text{distance attenuation}}\\
 &\quad\times
   \underbrace{
   \exp\!\left[
   \rho_{\ell i}^{{\rm 1B},{\rm ang}}\!\left(
     \vb d_{\ell i}^{{\rm 1B},{\rm in}}(\vb z),
     \vb d_{\ell i}^{\rm out}(\vb z)
   \right)\right]
   }_{\text{angular response}}
   \;\underbrace{\pi_{\ell i}^{\rm 1B}}_{\text{activation}},
 \end{aligned}
 \label{eq:effective_route_power}
\end{equation}
where $\beta$ indexes the receiving BS panel. Its overall power scale is $C_\beta=U_\beta e^{a_\beta}>0$, with a fixed training-derived calibration factor $U_\beta$ and a learned panel log-gain $a_\beta$. The parameter $A_i^{\rm 1B}$ is the learned relative strength of primitive $i$'s 1B NLoS branch. The factor $L_{\ell i}^{\rm 1B}(a,b)=d_0^4/(a^2b^2)$ models normalized large-scale distance attenuation at reference distance $d_0$, with $\bar d_{\ell i}^{{\rm 1B},{\rm in}}$ and $\bar d_{\ell i}^{\rm out}$ denoting the incoming and outgoing segment lengths, respectively. The log-power correction $f_{\ell i}^{{\rm 1B},{\rm dist}}$ compensates for attenuation-model mismatch and is parameterized by $\vb w_i^{{\rm 1B},{\rm dist}}\in\R^2$, the two learned slopes with respect to (w.r.t) the center-to-UE and center-to-BS log-distances. The angular log-response $\rho_{\ell i}^{{\rm 1B},{\rm ang}}$ takes the incident and outgoing unit directions and the primitive normal as geometric inputs. It combines a soft same-side preference relative to the tangent plane with a directional residual computed from eight geometric features. The residual coefficients $\vb\theta_i^{\rm ang}\in\R^8$ are learned and shared across the NLoS branches of primitive $i$ and across links. Finally, $\pi_{\ell i}^{\rm 1B}\in(0,1)$ is a soft activation combining the visibility of both segments with a learned location-dependent correction parameterized by $\vb w_i^{{\rm 1B},{\rm vis}}\in\R^9$. Details of parameterization and modelling is in Appendix \ref{sec:rendering_parameterization_power_para}

Each IP NLoS branch follows the same factorization in~Eq.~\eqref{eq:effective_route_power}, with its own relative strength $A_i^{\rm IP}$, log-distance coefficients $\vb w_i^{{\rm IP},{\rm dist}}\in\R^2$, and activation-correction coefficients $\vb w_i^{{\rm IP},{\rm vis}}\in\R^9$. The final primitive-to-BS segment determines the outgoing direction and the visibility reference used in $\pi_{\ell i}^{\rm IP}$.

For LoS propagation, the power conditional on LoS presence simplifies to $\omega_\ell^{\rm L}=C_\beta A_\beta^{\rm L}L_\ell^{\rm L}(\tau_\ell^{\rm L})e^{f_\ell^{\rm L}}$, where $A_\beta^{\rm L}>0$ is the panel-specific direct-path strength and $L_\ell^{\rm L}(\tau_\ell^{\rm L})$ models large-scale distance attenuation along the direct path. The location-dependent log-power correction $f_\ell^{\rm L}$ is parameterized by $\vb w_\beta^{{\rm L},{\rm pow}}\in\R^9$. The LoS presence probability $\pi_\ell^{\rm L,pri}$ combines direct-segment visibility with a learned location-dependent correction parameterized by $\vb w_\beta^{{\rm L},{\rm vis}}\in\R^9$. This probability is kept separate from the conditional power to support pilot-conditioned updates of LoS presence in Section~\ref{sec:pilot_conditioning}.

We collect the trainable radio-response parameters  for power attenuation into $\Theta_{\rm radio}
={}\{A_i^q,\vb w_i^{q,{\rm vis}},\vb w_i^{q,{\rm dist}}\}_{i,q\in\mathcal Q_{\rm N}}
\cup\{\vb\theta_i^{\rm ang}\}_i\cup\{A_\beta^{\rm L},\vb w_\beta^{{\rm L},{\rm vis}},\vb w_\beta^{{\rm L},{\rm pow}},a_\beta\}_\beta$, with $\mathcal Q_{\rm N}$ collecting the 1B and IP NLoS branches.

\subsubsection{Delay-beam power rendering}
This subsection renders the scene representation and its Gaussian-primitive propagation responses into a delay-beam domain power pattern. As mentioned in Eq. \eqref{eq:pathwise_delay_beam}, finite bandwidth $\mathcal B=N\Delta f$ and finite array aperture limit the delay and angular resolution, respectively. Hence, paths with off-grid delays $\tau$ or arrival directions $\vb d$ spread power across neighboring delay bins and receive beams. We model this leakage using a delay kernel $K_\tau$ and a receive-beam kernel $K_{\ell b}$. Specifically, the contribution of NLoS branch $q$ from primitive $i$ to delay bin $n$ and receive beam $b$ is given by
\begin{equation}
 \begin{aligned}
 P_{\ell i}^q[n,b]&=\int_{\R^2}g_i(\vb z)\,\omega_{\ell i}^q(\vb z)\\
 &\quad\times K_\tau(n,\tau_{\ell i}^q(\vb z))
 K_{\ell b}(\vb q_i(\vb z))\,\mathrm d\vb z,
 \end{aligned}
 \label{eq:render}
\end{equation}
where $g_i(\vb z)$ in~Eq.~\eqref{eq:integration_density} weights the contributions across the primitive's scattering region. The delay and beam kernels are derived from the finite inverse DFT and the receive-array response mentioned in Eq. \eqref{eq:pathwise_delay_beam},  and are given by 
\begin{subequations}
\label{eq:delay_beam_kernels}
\begin{align}
K_\tau(n,\tau)&=\left|\frac{1}{N}\sum_{m=0}^{N-1}e^{\mathrm j2\pi m(n-\mathcal B\tau)/N}\right|^2,
\label{eq:delay_kernel}\\
K_{\ell b}(\vb q)&=\left|\left[\vb a_{\rm BS}\!\left(\frac{\vb q-\vb r_\ell^{\rm BS}}{\|\vb q-\vb r_\ell^{\rm BS}\|}\right)^{\TT}\mb U_\ell\right]_b\right|^2,
\label{eq:beam_kernel}
\end{align}
\end{subequations}

Finally, combining the LoS and NLoS contributions yields the non-coherent delay-beam power prior, consistent with the power definition in~Eq.~\eqref{eq:non-coherent_power}, as follows 
\begin{subequations}
\label{eq:components}
\begin{align}
\mb P_\ell^{\rm pri}&=\mb P_\ell^{\rm N}+\pi_\ell^{\rm L,pri}\mb C_\ell^{\rm L},
\label{eq:rendered_prior}\\
\text{with}\quad\mb P_\ell^{\rm N}&=\sum_{i=1}^{I}\sum_{q\in\mathcal Q_{\rm N}}\mb P_{\ell i}^q,
\label{eq:rendered_nlos}
\end{align}
\end{subequations}
where $\mb C_\ell^{\rm L}$ is the LoS power pattern conditional on LoS presence, with entries $[\mb C_\ell^{\rm L}]_{n,b}=\omega_\ell^{\rm L}K_\tau(n,\tau_\ell^{\rm L})K_{\ell b}(\vb u_\ell)$.

The trainable scene parameters are collectively denoted by $\Theta_{\rm scene}=\Theta_{\rm geom}\cup\Theta_{\rm IP}\cup\Theta_{\rm radio}$, whose training is detailed in Section~\ref{sec:offline_learning}. Appendix~\ref{sec:rendering_parameterization} provides the feature definitions and initialization.

\subsection{RF-Conditioned CE}
\label{sec:pilot_conditioning}

Following Challenge 2 in Section~\ref{sec:problem_formulation}, we develop a hierarchical channel prior model to adapt the learned multipath prior in~Eq.~\eqref{eq:rendered_prior} to the current sparse pilots for instantaneous CE estimator.

\subsubsection{Hierarchical channel prior}
To balance adaptability and computational efficiency, we introduce two discrete random variables: (i) a link-level LoS state $s_\ell\in\{0,1\}$ with learned prior $p(s_\ell)=\operatorname{Bern}(s_\ell;\pi_\ell^{\rm L,pri})$ to accommodate abrupt changes in LoS presence; and (ii) a beam-wise power scale\footnote{We use a discrete distribution for the beam-wise power scales to enable efficient marginalization.} $r_{\ell b}\in\mathcal V=\{v_1,\ldots,v_J\}$ to account for mismatch between the non-coherent power prior and the instantaneous coherent power pattern. The beam-wise scales share a learned prior $q^{\rm pri}(r)$ across beams and links, with its parameterization detailed in Appendix~\ref{sec:rendering_parameterization_RF_para}. This prior satisfies $\sum_{r\in\mathcal V}r q^{\rm pri}(r)=1$ to preserve the rendered mean power. The LoS state $s_\ell$  and beam  scales $r_{\ell b}$ are assumed independent.

Let $\vb r_\ell=[r_{\ell0},\ldots,r_{\ell,M-1}]^{\TT}$. Our objective is to obtain the posterior mean of the channel, conditioned on the received pilots $\mb Y_\ell^0$ and the rendered delay-beam prior $\mb P_\ell^{\rm N}$ and $\mb C_\ell^{\rm L}$, as follows
\begin{equation}
 \begin{aligned}
 \widehat{\mb X}_\ell^0
 &=\E[\mb X_\ell^0\mid
 \mb Y_\ell^0,\mb P_\ell^{\rm N},\mb C_\ell^{\rm L}]\\
 &=\sum_{s_\ell,\vb r_\ell}\int\mb X_\ell^0\,
 p(s_\ell,\vb r_\ell,\mb X_\ell^0\mid
 \mb Y_\ell^0,\mb P_\ell^{\rm N},\mb C_\ell^{\rm L})
 \,\mathrm d\mb X_\ell^0.
 \end{aligned}
 \label{eq:ce_mmse_target}
\end{equation}
whose joint posterior probability is given by
\begin{equation}
\label{eq:ce_joint_model}
\begin{aligned}
 &p(s_\ell,\vb r_\ell,\mb X_\ell^0\mid
 \mb Y_\ell^0,\mb P_\ell^{\rm N},\mb C_\ell^{\rm L})=p(s_\ell\mid
 \mb Y_\ell^0,\mb P_\ell^{\rm N},\mb C_\ell^{\rm L})\times\\
 &\prod_{b=0}^{M-1}\!\Bigl[
   p(r_{\ell b}\mid s_\ell,\vb y_{\ell b}^0,
   \mb P_\ell^{\rm N},\mb C_\ell^{\rm L})
   p(\vb x_{\ell b}^0\mid s_\ell,r_{\ell b},\vb y_{\ell b}^0,
   \mb P_\ell^{\rm pri},\mb C_\ell^{\rm L})
   \Bigr].
\end{aligned}
\end{equation}

\begin{figure}[!tbp]
 \centering
 \includegraphics[width=0.8\columnwidth]{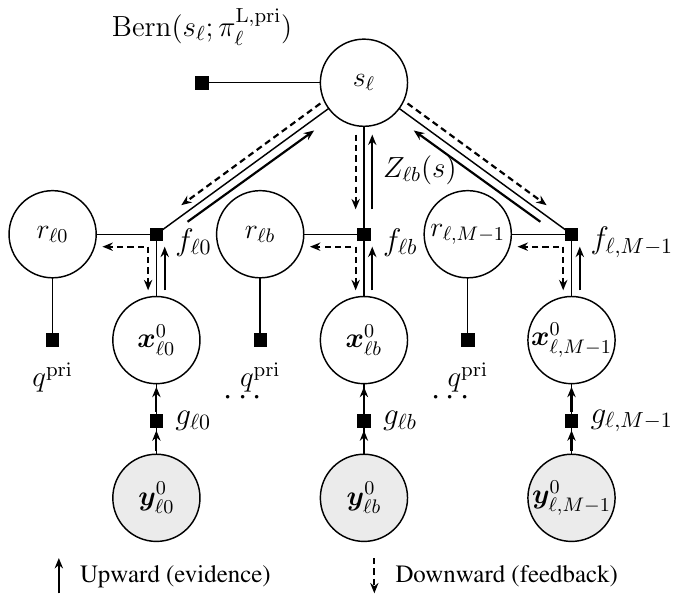}
 \caption{Tree-structured factor graph of the hierarchical CE model, with the link index $\ell$ omitted.}
 \label{fig:ce_factor_graph}
\end{figure}

The hierarchical model in Eq.~\eqref{eq:ce_joint_model} is illustrated in Fig.~\ref{fig:ce_factor_graph}, which contains four types of factors: the LoS prior $p(s_\ell)$, the beam-scale prior $q^{\rm pri}(r_{\ell b})$, the conditional channel prior $f_{\ell b}(s,r,\vb x)=\CN(\vb x;\vb0,\mb R_{\ell b}(s,r))$, with $\mb R_{\ell b}(s,r)=r\Diag\!\bigl([\mb P_\ell^{\rm N}+s\mb C_\ell^{\rm L}]_{:,b}\bigr)$, and the pilot likelihood $g_{\ell b}(\vb x)=\CN(\vb y_{\ell b}^0;\mb A\vb x,\sigma_\ell^2\mb I)$. Exploiting this tree structure, we perform one upward pass and one downward pass to compute the state posterior probabilities, which help obtain the posterior mean estimator in Eq.~\eqref{eq:ce_mmse_target}.

\emph{Upward update.}
The upward direction updates the posterior probability of each LoS
state using the received pilots along
$\vb y_{\ell b}^0\to g_{\ell b}\to\vb x_{\ell b}^0
\to f_{\ell b}\to s_\ell$.
With $m$ denoting a message, the variable node $\vb x_{\ell b}^0$
forwards the pilot likelihood from $g_{\ell b}$ to $f_{\ell b}$ as
$m_{\vb x_{\ell b}^0\to f_{\ell b}}(\vb x)
\propto g_{\ell b}(\vb x)$.
Since $f_{\ell b}$ connects the LoS state, beam scale, and channel,
its message to $s_\ell$ requires marginalizing the other two
variables.
First, marginalizing the channel gives the conditional pilot
likelihood
$\mathcal L_{\ell b}(s,r)
=\int f_{\ell b}(s,r,\vb x)g_{\ell b}(\vb x)\,
\mathrm d\vb x
=\CN(\vb y_{\ell b}^0;\vb0,\mb K_{\ell b}(s,r))$,
where
$\mb K_{\ell b}(s,r)
=\mb A\mb R_{\ell b}(s,r)\mb A^{\HH}
+\sigma_\ell^2\mb I$
is the conditional pilot covariance.
Then, marginalizing the beam scale gives
$Z_{\ell b}(s)\triangleq
\sum_{r\in\mathcal V}q^{\rm pri}(r)\mathcal L_{\ell b}(s,r)$,
yielding the upward message
$m_{f_{\ell b}\to s_\ell}(s)\propto Z_{\ell b}(s)$.
Combining these messages across beams with the LoS prior and
normalizing over the two states gives
\begin{align}
&p(s_\ell=s\mid
\mb Y_\ell^0,\mb P_\ell^{\rm pri},\mb C_\ell^{\rm L})
\notag\\
&\quad=
\frac{p(s_\ell=s)\prod_{b=0}^{M-1}Z_{\ell b}(s)}
{\sum_{s'\in\{0,1\}}
p(s_\ell=s')\prod_{b=0}^{M-1}Z_{\ell b}(s')},
\quad s\in\{0,1\}.
\label{eq:ce_upward}
\end{align}
The updated LoS presence probability is
$\pi_\ell^{\rm L,pos}
=p(s_\ell=1\mid
\mb Y_\ell^0,\mb P_\ell^{\rm pri},\mb C_\ell^{\rm L})$.

\emph{Downward update.}
The downward pass updates the joint posterior of the LoS state
and beam scale for each beam.
The variable node $s_\ell$ sends the message
$m_{s_\ell\to f_{\ell b}}(s)
\propto p(s_\ell=s)\prod_{b'\ne b}Z_{\ell b'}(s)$
to $f_{\ell b}$, combining the LoS prior with the incoming
messages from all beams other than $b$.
At $f_{\ell b}$, combining this message with the local pilot
evidence and beam-scale prior gives the joint state posterior
$p^{\rm pos}_{\ell b}(s,r)\triangleq
p(s_\ell=s,r_{\ell b}=r\mid
\mb Y_\ell^0,\mb P_\ell^{\rm pri},\mb C_\ell^{\rm L})
\propto m_{s_\ell\to f_{\ell b}}(s)
q^{\rm pri}(r)\mathcal L_{\ell b}(s,r)$, which, after normalization, gives 
\begin{equation}
\label{eq:ce_downward}
p^{\rm pos}_{\ell b}(s,r)
=
(\pi_\ell^{\rm L,pos})^s
(1-\pi_\ell^{\rm L,pos})^{1-s}
\frac{q^{\rm pri}(r)\mathcal L_{\ell b}(s,r)}
{Z_{\ell b}(s)}.
\end{equation}

\emph{Channel reconstruction.} Averaging the state-conditioned Gaussian means with $p^{\rm pos}_{\ell b}(s,r)$ gives the posterior channel estimate in Eq. \eqref{eq:ce_mmse_target} as follows
\begin{equation}
\label{eq:ce_reconstruction}
 \widehat{\vb x}_{\ell b}^0
 =\E[\vb x_{\ell b}^0\mid
 \mb Y_\ell^0,\mb P_\ell^{\rm pri},\mb C_\ell^{\rm L}]
 =\sum_{s,r}p^{\rm pos}_{\ell b}(s,r)\vb\mu_{\ell b}(s,r),
\end{equation}
with  $\quad\vb\mu_{\ell b}(s,r)
 =\mb R_{\ell b}(s,r)\mb A^{\HH}
 \mb K_{\ell b}(s,r)^{-1}\vb y_{\ell b}^0$ being the posterior mean. The corresponding posterior variance is $[\mb V_\ell^0]_{:,b}=\sum_{s,r}p^{\rm pos}_{\ell b}(s,r)\allowbreak\bigl[\operatorname{diag}\!\bigl(\mb\Sigma_{\ell b}(s,r)\bigr)+\lvert\vb\mu_{\ell b}(s,r)-\widehat{\vb x}_{\ell b}^0\rvert^2\bigr]$, with  $\mb\Sigma_{\ell b}(s,r)=\mb R_{\ell b}(s,r)-\mb R_{\ell b}(s,r)\mb A^{\HH}\mb K_{\ell b}(s,r)^{-1}\mb A\mb R_{\ell b}(s,r)$. 

To compare with the non-coherent delay-beam power prior in Fig.~\ref{fig:prior_comparison}, we define the RF-updated delay-beam power prior, $\mb P_\ell^{\rm pos}$, by averaging over the joint states' posterior as follows
\begin{equation}
 [\mb P_\ell^{\rm pos}]_{:,b}
 \triangleq\sum_{s,r}p_{\ell b}(s,r)
 \operatorname{diag}\!\bigl(\mb R_{\ell b}(s,r)\bigr).
 \label{eq:posterior_state_power}
\end{equation}

The involved trainable parameters in this section are collected as $\Theta_{\rm scale}=\{h_{\rm v},m_{\rm v}\}$, which specify the beam-scale prior $q^{\rm pri}$ shared across beams and links. The parameterization details and training details are specified in Appendix \ref{sec:rendering_parameterization_RF_para} and Section~\ref{sec:offline_learning}, respectively.

\subsection{Geometry- and RF-Conditioned CP}
\label{sec:structured_temporal_covariance}

We address Challenge 3 in Section~\ref{sec:problem_formulation}
by exploiting the learned multipath prior, the estimated channel,
and its uncertainty.
Specifically, we combine UE motion and two consecutive pilot
packets with the propagation geometry to refine path-wise
Doppler shifts.
The geometric references help reduce phase ambiguity over the
pilot interval, while the refined Doppler shifts define a temporal
covariance for predicting the coherent superposition of unresolved
components.
For notational simplicity, we denote the symbol indices of the
two most recent pilot packets by $t_-=-T$ and $t_+=0$,
respectively, and suppress the link index $\ell$ where unambiguous.

UE motion changes the propagation delays, whose rates of change
provide geometric Doppler references.
For NLoS branch $q$ of primitive $i$, the refined Doppler shift
is modeled as
\begin{equation}
f_{\ell i}^{q}(\vb z)
=f_{\ell i}^{q,{\rm geo}}(\vb z)
+\delta f_{\ell i}^{q}(\vb z),
\label{eq:refined_doppler}
\end{equation}
where
$f_{\ell i}^{q,{\rm geo}}(\vb z)
=-f_{\rm c}
[\nabla_{\vb u_\ell}\tau_{\ell i}^q(\vb z)]^{\TT}\vb v_\ell$
is the geometric Doppler reference and
$\delta f_{\ell i}^{q}(\vb z)$ is the RF-informed correction.
The delay gradient is evaluated at the current UE location.
For IP branches, it includes the derivative of the
position-dependent excess delay $\Delta\tau_{\ell i}^{\rm IP}$
in Eq.~\eqref{eq:implicit_delay}.
The same construction applies to LoS propagation, with
$f_\ell^{{\rm L},{\rm geo}}
=-f_{\rm c}(\nabla_{\vb u_\ell}\tau_\ell^{\rm L})^{\TT}\vb v_\ell$
and
$f_\ell^{\rm L}=f_\ell^{{\rm L},{\rm geo}}+\delta f_\ell^{\rm L}$.
The RF-informed corrections are parameterized using the outputs
of a shared network, as detailed in
Appendix~\ref{sec:temporal_details}.

For a symbol lag $t-t'$, the refined Doppler induces the temporal phase factor
$e^{\mathrm j2\pi f_{\ell i}^{q}(\vb z)(t-t')T_{\rm s}}$, where $T_{\rm s}$ is the OFDM symbol duration. For each delay-beam bin $(n,b)$, the temporal covariance  is obtained by multiplying each path's rendered power contribution by its corresponding phase factor, and summing over all paths.% 
\footnote{The quadrature nodes
and their corresponding summation for each Gaussian primitive
are omit for notation simplicity in this section. When taking into account, each quadrature node should includes the Gaussian quadrature weight $g_i(\vb z)$ as in Eq.~\eqref{eq:render}, together with the propagation power and delay-beam kernels.} The resultant temporal covariance is given by
\begin{equation}
\begin{aligned}
k^{t,t'}[n,b;s]
&=\sum_{i,q}P_{\ell i}^{q}[n,b]\,
e^{\mathrm j2\pi f_{\ell i}^{q}(t-t')T_{\rm s}}\\
&\quad+s[\mb C_\ell^{\rm L}]_{n,b}\,
e^{\mathrm j2\pi f_\ell^{\rm L}(t-t')T_{\rm s}}.
\end{aligned}
\label{eq:two_anchor_kernel}
\end{equation}

We then introduce the pilot observations to enhance CP.
For each beam, we stack the two pilot observations as
$\overline{\vb y}_b
=[(\vb y_b^{t_-})^{\TT},(\vb y_b^{t_+})^{\TT}]^{\TT}
\in\C^{2N_{\rm p}}$,
and let
$\mathcal Y^{\rm CP}
=\{\overline{\vb y}_b\}_{b=0}^{M-1}$
collect the observations across all beams.
From Eq.~\eqref{eq:beam_observation}, the likelihood of
$\overline{\vb y}_b$ conditioned on $(s,r)$ is given by
\begin{subequations}
\label{eq:two_anchor_state_cov}
\begin{align}
\mathcal L_b^{\rm CP}(s,r)
&=\CN\!\left(\overline{\vb y}_b;\vb0,\mb C_b(s,r)\right),\\
\text{with}\quad
[\mb C_b(s,r)]_{aa'}
&=\mb A\mb R_b^{t_a,t_{a'}}(s,r)\mb A^{\HH}
+\delta_{aa'}\sigma_\ell^2\mb I,\\
\mb R_b^{t,t'}(s,r)
&=r\Diag\!\left(k^{t,t'}[:,b;s]\right),
\label{eq:cp_pilot_covariance}
\end{align}
\end{subequations}
where $a,a'\in\{-,+\}$ index the two pilot packets, and $[\mb C_b(s,r)]_{aa'}$ denotes the corresponding.

Hence, for each state pair $(s,r)$, the state-conditioned channel mean is given by
\label{eq:two_anchor_conditional}
\begin{align}
\vb\mu_b^t(s,r)
&=\begin{bmatrix}
\mb R_b^{t,t_-}(s,r)\mb A^{\HH}&
\mb R_b^{t,t_+}(s,r)\mb A^{\HH}
\end{bmatrix}\mb C_b(s,r)^{-1}\overline{\vb y}_b,
\label{eq:cp_conditional_mean}
\end{align}
and averaging these conditional means over the joint state posterior
gives the posterior channel prediction for $t=1,\ldots,T-1$ as follows
\begin{equation}
\bigl[\widehat{\mb X}_\ell^t\bigr]_{:,b}
=\sum_{s,r}
p(s_\ell=s,r_{\ell b}=r\mid\mathcal Y^{\rm CP})
\vb\mu_b^t(s,r),
\label{eq:two_anchor_prediction}
\end{equation}
where $p(s_\ell=s,r_{\ell b}=r\mid\mathcal Y^{\rm CP})$
is obtained by replacing the single-packet likelihood in
the upward and downward updates of
Eqs.~\eqref{eq:ce_upward} -~\eqref{eq:ce_downward}
with $\mathcal L_b^{\rm CP}(s,r)$, while retaining
the learned LoS and beam-scale priors. 

The involved trainable parameters for CP are collected into $\Theta_{\rm CP}$ of the shared Doppler network,
which will be detailed in
Section~\ref{sec:offline_learning}.

\subsection{Offline Learning}
\label{sec:offline_learning}
The overall GeoBayes-CR framework is illuminated in Fig.~\ref{fig:method_pipeline}, whose offline learning
proceeds in two stages.
We first jointly learn the scene representation and beam-scale
prior for CE, then hold these parameters fixed while training
the Doppler network for CP.
All learned parameters remain fixed during online inference.

\subsubsection{Learning the spatial multipath prior for CE}
Starting from the mesh-based initialization, we jointly optimize
$\Theta_{\rm sp}=\Theta_{\rm scene}\cup\Theta_{\rm scale}$,
defined in Sections~\ref{sec:geometry_power_rendering1}
and~\ref{sec:pilot_conditioning}, using training RF observations
and reference channels.
For known BS geometry, the spatial scene representation maps
the UE location and receive-panel index to the quantities
defining the location-dependent power prior:
\begin{equation}
(\vb u_\ell,\beta)
\xrightarrow{\Theta_{\rm scene}}
\bigl(
\mb P_\ell^{\rm N},
\mb C_\ell^{\rm L},
\pi_\ell^{\rm L,pri}
\bigr).
\label{eq:spatial_parameter_mapping}
\end{equation}

Let $\E_{\mathcal T}$ denote averaging over the training data.
The spatial training objective combines reconstruction accuracy,
RF distribution fitting, parameter regularization, and
energy calibration, and is given by
\begin{subequations}
\label{eq:loss}
\begin{gather}
\mathcal L_{\rm joint}(\Theta_{\rm sp})
=J_{\rm CE}+\eta_Q Q
+\lambda_{\rm reg}\mathcal R
+r(u)\lambda_P J_P,
\label{eq:spatial_training_objective}\\
J_{\rm CE}
=\E_{\mathcal T}\!\left[
\|\widehat{\mb X}_\ell^0-\mb X_\ell^0\|_{\rm F}^2/
\|\mb X_\ell^0\|_{\rm F}^2
\right].
\label{eq:ce_training_error}
\end{gather}
\end{subequations}
Here, $J_{\rm CE}$ measures single-packet channel reconstruction
NMSE.
To better fit the RF observations, we also include the
posterior-weighted fitting loss $Q$ as follows
\begin{equation}
\begin{aligned}
Q=-\E_{\mathcal T}\!\Bigg[\frac{1}{D_\ell}\Bigg\{
&\sum_{s_\ell}
p(s_\ell\mid\mathcal Y_\ell^{\rm all})
\log p(s_\ell)\\
&+\sum_{b=0}^{M-1}\sum_{s_\ell,r_{\ell b}}
p(s_\ell,r_{\ell b}\mid\mathcal Y_\ell^{\rm all})\\
&\quad\times\Big[
\log q^{\rm pri}(r_{\ell b})
+\log\mathcal L_{\ell b}^{\rm all}
(s_\ell,r_{\ell b})
\Big]\Bigg\}\Bigg],
\end{aligned}
\label{eq:training_joint_density}
\end{equation}
where $\mathcal Y_\ell^{\rm all}$ collects the full-band noisy
training observations of link $\ell$, and $D_\ell$ is their
total number of complex entries.
These posterior probabilities are obtained by combining
(i) the LoS prior, (ii) the beam-scale prior, and
(iii) the conditional observation likelihood, wherein
$\mathcal L_{\ell b}^{\rm all}(s,r)$ is the conditional
likelihood of the full-band training observations in beam $b$.
Thus, state pairs $(s,r)$ that are better supported by the RF observations will 
receive greater weight when updating the learned prior.

Eq. \eqref{eq:ce_training_error} also penalizes the total energy mismatch in early training stage by 
\begin{equation}
J_P=\E_{\mathcal T}\!\left[
\left(10\log_{10}\frac{M_\ell}{z_\ell}\right)^2
\right],
\label{eq:training_energy_loss}
\end{equation}
where $M_\ell$ is the total rendered delay-beam prior energy
before pilot conditioning, and $z_\ell$ is the reference
channel energy over the same delay-beam region.
The regularizer $\mathcal R$ penalizes squared parameter
deviations from initialization.
The coefficients $\eta_Q$, $\lambda_{\rm reg}$, and
$\lambda_P$ control the loss weights, while $r(u)$ schedules
the energy-calibration term over training progress $u$.

\subsubsection{Learning Doppler refinement for CP}
During the CP training stage, we keep $\Theta_{\rm sp}$ fixed
and train $\Theta_{\rm CP}$ using a shared multilayer
perceptron (MLP), with its input features, output
parameterizations, and layer structure specified in
Appendix~\ref{sec:temporal_details}.
The resulting Doppler refinement module provides the mapping as follows
\begin{equation}
(\vb u_\ell,\beta,\vb v_\ell,\mathcal Y^{\rm CP})
\xrightarrow{\Theta_{\rm CP}}
\bigl(
\delta f_\ell^{\rm L},
\{\delta f_{\ell i}^{q}(\vb z)\}_{i,q}
\bigr).
\label{eq:doppler_refinement_mapping}
\end{equation}

Then, following the CP procedure in
Section~\ref{sec:structured_temporal_covariance},
we formulate the training loss as
\begin{equation}
\mathcal L_{\rm CP}(\Theta_{\rm CP})
=\E_{\ell}\!\Bigg[
\frac{1}{2}\sum_{t>0}
\frac{\|\widehat{\mb X}_\ell^t-\mb X_\ell^t\|_{\rm F}^2}
     {\|\mb X_\ell^t\|_{\rm F}^2}+0.1\,
\frac{\|\widehat{\mb X}_\ell^0-\mb X_\ell^0\|_{\rm F}^2}
     {\|\mb X_\ell^0\|_{\rm F}^2}
\Bigg],
\label{eq:cp_loss}
\end{equation}
where the first term measures future channel prediction error, and the second term evaluates reconstruction at the current
symbol using the same two-packet conditioning.

%\subsubsection{Online inference}

\section{Simulation and Measurement Results}
\label{sec:results}
\begin{figure*}[t]
\centering
\includegraphics[width=0.9\textwidth]{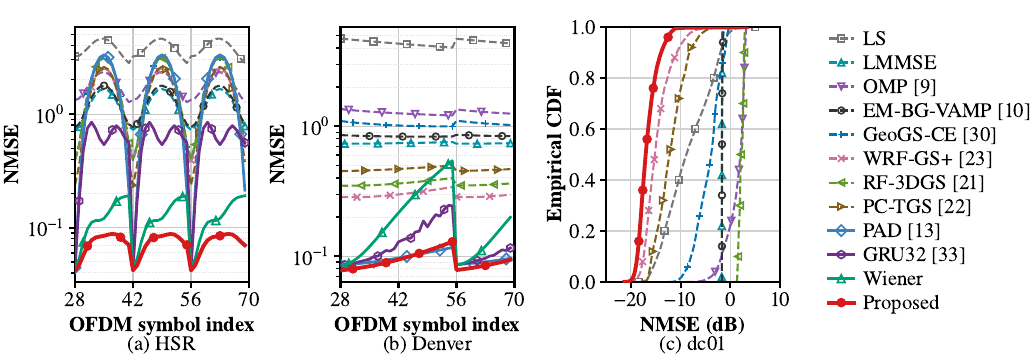}
\caption{Channel recovery performance in terms of NMSE for three
datasets: (a) CE and CP on HSR (pilot updates every 14 symbols),
(b) CE and CP on Denver at $90\,\mathrm{km/h}$ (pilot updates every
28 symbols), and (c) empirical cumulative distribution function
(CDF) of CE on measured dc01 channels.}
\label{fig:ce_cp_comparison}
\end{figure*}

\begin{figure*}[!tp]\centering
\includegraphics[width=.92\textwidth]{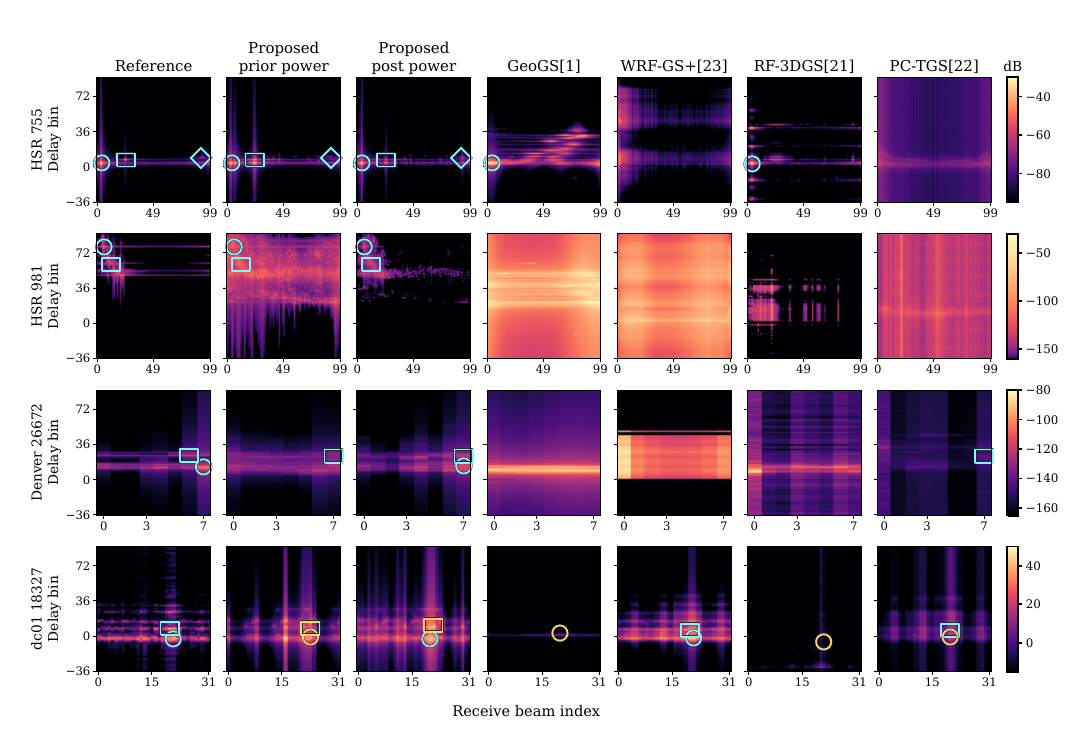}
\caption{Delay-beam power pattern at OFDM symbol~0 for HSR, Denver, and dc01. From left to right: instantaneous GT channel reference,
GeoBayes-CR prior power  in~Eq.~\eqref{eq:rendered_prior}, GeoBayes-CR posterior power in~Eq.~\eqref{eq:posterior_state_power}, and four learning baseline priors. Circles, rectangles,
and the diamond mark selected matching peaks on HSR (blue for exact match and yellow for close match).}
\label{fig:prior_comparison}
\end{figure*}

\begin{figure}[!tbp]\centering
\includegraphics[width=.96\columnwidth]{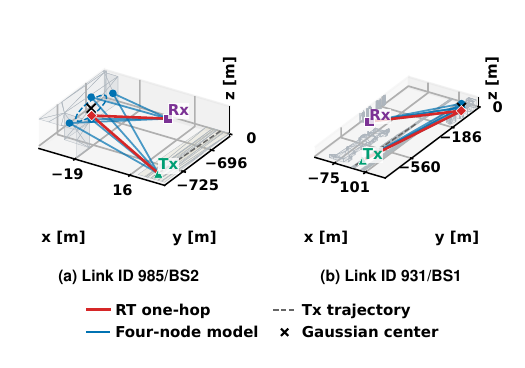}
\caption{Learned primitive routes (blue) and the dominant single-interaction
ray-traced path (red) on two HSR links. Dashed circles denote Gaussian
primitives and dots mark the integration points.}
\label{fig:routes_comparison}
\end{figure}
This section evaluates the CE and CP performance of the proposed GeoBayes-CR framework across two ray-traced high-mobility scenarios and one measured wideband dataset, together with visualizations of the learned propagation structure and an ablation study. 

\subsection{Experimental Setup and Baselines}
\label{sec:exp_setup}
We consider three wideband datasets whose key parameters are summarized in Table~\ref{tab:scene_settings}: (i)~\emph{HSR}, a Sionna-RT high-speed railway scenario modeled after the Guangshen Line at approximately $350\,\text{km/h}$; (ii)~\emph{Denver}, a Wireless InSite urban vehicular RT scenario at $90\,\text{km/h}$; and (iii)~\emph{dc01}, a real-world measured wideband dataset from the distributed channel sounder at the University of Stuttgart. Both CE and CP are evaluated on HSR and Denver, whereas only CE is evaluated on dc01 because of its negligible user mobility.\footnote{Publicly available real wideband measurement datasets at high mobility remain limited.} For all datasets, the spatial model is trained for
$36$ epochs with a batch size of eight links. Both spatial model and Doppler refinement network are trained using Adam for 36 epochs on each
dataset, with a batch size of eight links.
The learning rates are $10^{-4}$ for primitive position and orientation parameters, $3\times10^{-5}$ for log scattering widths, $3\times10^{-3}$ for panel calibration parameters, and $10^{-3}$ for the remaining trainable parameters.

In all three scenarios, the spatial representation employs $I=1024$ Gaussian primitives, each integrated over four quadrature nodes. Following 5G NR comb-pilot practice, we use $N_{\rm p}=36$ pilots for full-band channel recovery unless otherwise specified. For the ray-traced HSR and Denver channels, additive noise is generated at a signal-to-noise ratio of $10\,\text{dB}$. For dc01, estimation is performed directly on the measured CSI without adding synthetic noise.

We compare the proposed GeoBayes-CR framework against representative CE and CP baselines listed as follows
\begin{itemize}
\item \emph{Classic low-complexity CE:}  least square (LS), and
linear MMSE (LMMSE) without prior covariance.
\item \emph{Sparse and Bayesian CE:} orthogonal matching pursuit (OMP)~\cite{tropp2007omp} and
EM-based Bernoulli-Gaussian vector approximate message passing (EM-BG-VAMP)~\cite{rangan2019vamp}.
\item \emph{Learning-based CE:} GeoGS-CE~\cite{geogsce}, WRF-GS+~\cite{wen2026}, RF-3DGS~\cite{zhang2026rf3dgs}, and
PC-TGS~\cite{xue2026pctgs}.
\item \emph{CP:} zero-order hold (Hold), scalar-$\alpha$ extrapolation,
Prony-based angular--delay prediction (PAD)~\cite{yin2020},
a single-layer gated recurrent unit with 32 hidden units (GRU32)~\cite{cho2014gru}, and recursive one-step Wiener prediction (Wiener).
\end{itemize}
To isolate temporal prediction accuracy, all five CP baselines start from the proposed single-packet CE estimates at pilot arrivals, whereas the nine CE baselines extrapolate their own anchor estimates using the same scalar rule.

\begin{table}[!tbp]\centering
\caption{Dataset and System Parameters.}
\label{tab:scene_settings}
\renewcommand{\arraystretch}{1.12}
\footnotesize
\begin{tabular*}{\columnwidth}{@{\extracolsep{\fill}}lrrr@{}}\hline\hline
Parameter & HSR & Denver & dc01\\\hline
Subcarriers $N$ & 1024 & 1024 & 1024\\
Bandwidth (MHz) & 15.36 & 50 & 50\\
Receive beams $M$ & 100 & 8 & 32\\
Training links & 1068 & 522 & 35874\\
Evaluation links & 532 & 266 & 10716\\
Nominal pilots $N_{\rm p}$ & 36 & 36 & 36\\
Evaluated tasks & CE/CP & CE/CP & CE only\\\hline\hline

\end{tabular*}
\end{table}

\subsection{CE and Learned Power Structure}
\label{sec:ce_results}
Fig.~\ref{fig:ce_cp_comparison} first presents the CE performance across all three datasets, showing the mean NMSE on HSR in Fig.~\ref{fig:ce_cp_comparison}(a) and Denver in Fig.~\ref{fig:ce_cp_comparison}(b) at the initial pilot symbol, together with the empirical CDF of per-link CE NMSE on dc01 in Fig.~\ref{fig:ce_cp_comparison}(c). Across all three datasets, the proposed GeoBayes-CR estimator achieves the lowest CE NMSE, outperforming the strongest baseline by $7.27\,\text{dB}$ on HSR (PC-TGS) and $5.65\,\text{dB}$ on Denver (WRF-GS+). On the real-world dc01 measurements in Fig.~\ref{fig:ce_cp_comparison}(c), the proposed framework likewise achieves the best accuracy, reaching below $-10\,\text{dB}$ NMSE on $99.6\%$ of all evaluated links compared with $92.7\%$ for the strongest competing baseline (WRF-GS+).

Fig.~\ref{fig:prior_comparison} compares the rendered prior power pattern $\mb P_\ell^{\rm pri}$ in~Eq.~\eqref{eq:rendered_prior} and the RF-updated posterior power pattern $\mb P_\ell^{\rm pos}$ obtained from~Eq.~\eqref{eq:posterior_state_power} (using 36 pilots) against four learning baseline priors. Across all three datasets, the proposed prior captures the dominant propagation components in links with sparse paths (rows~1, 3, and~4). Even in the challenging NLoS link with many overlapping multi-bounce paths (row~2 of Fig.~\ref{fig:prior_comparison}, with no LoS and 49 NLoS paths, of which 23 single-interaction diffraction paths account for $66.1\%$ of the incoherent power), the geometry-constructed multi-path prior still captures the primary components, while conditioning on the RF measurements further suppresses falsely predicted paths. Fig.~\ref{fig:routes_comparison} further examines the geometric correspondence between the learned primitives and the ground-truth (GT) dominant single-interaction ray-traced paths in the HSR scene. For links dominated by LoS or specular 1B NLoS propagation, the predicted routes generated by the Gaussian primitives align closely with the ground-truth reflecting structures and reflection points.

% Fig. 9
\begin{figure*}[!tp]\centering
\begin{minipage}[c]{192bp}\centering
  {\footnotesize (a) dc01\par}
  \includegraphics[width=0.9\linewidth]{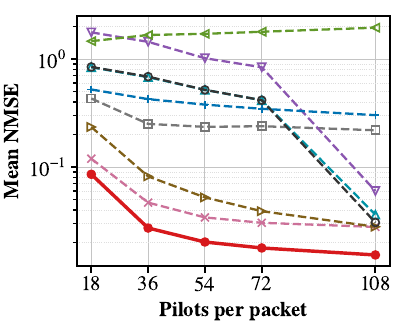}
\end{minipage}\hspace{4bp}%
\begin{minipage}[c]{192bp}\centering
  {\footnotesize (b) Denver\par}
  \includegraphics[width=0.9\linewidth]{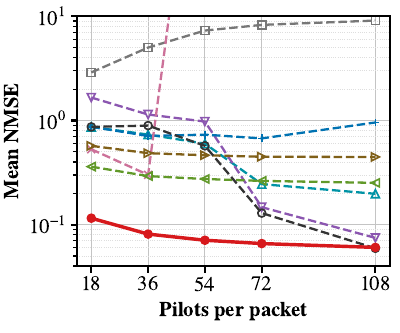}
\end{minipage}\hspace{4bp}%
\begin{minipage}[c]{105.5bp}\centering
  \includegraphics[width=0.9\linewidth]{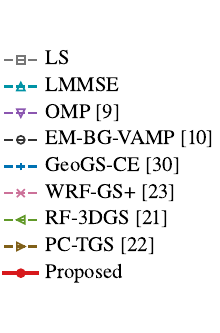}
\end{minipage}\par
\caption{CE NMSE versus pilot count $N_{\rm p}$.
The vertical axis in (b) is limited to $10^1$.}
\label{fig:pilot_budget}
\end{figure*}

% Fig. 10
\begin{figure*}[!tp]\centering
\begin{minipage}[c]{192bp}\centering
  {\footnotesize (a) HSR\par}
  \includegraphics[width=0.9\linewidth]{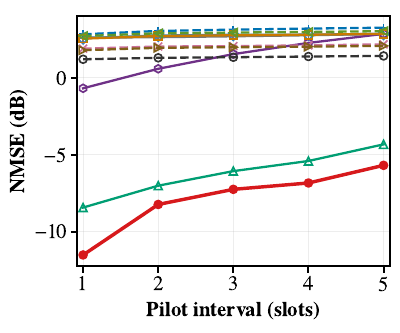}
\end{minipage}\hspace{4bp}%
\begin{minipage}[c]{192bp}\centering
  {\footnotesize (b) Denver\par}
  \includegraphics[width=0.9\linewidth]{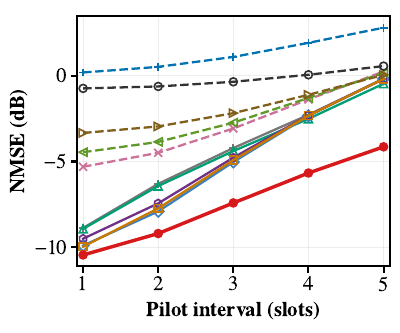}
\end{minipage}\hspace{4bp}%
\begin{minipage}[c]{105.5bp}\centering
  \includegraphics[width=0.9\linewidth]{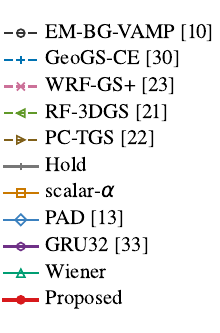}
\end{minipage}\par
\caption{CP NMSE versus the prediction period.}
\label{fig:two_anchor_cp}
\end{figure*}

% \begin{figure*}[!tp]\centering
% \begin{minipage}[c]{.35\textwidth}\centering
%   {\footnotesize (a) dc01\par}
%   \includegraphics[width=0.8\linewidth]{figures/Fig9_ce_dc01.pdf}
% \end{minipage}\hfill%
% \begin{minipage}[c]{.35\textwidth}\centering
%   {\footnotesize (b) Denver\par}
%   \includegraphics[width=0.8\linewidth]{figures/Fig9_ce_denver.pdf}
% \end{minipage}\hfill%
% \begin{minipage}[c]{.16\textwidth}\centering
%   \includegraphics[width=\linewidth]{figures/fig9_legend.pdf}
% \end{minipage}\par
% \caption{CE NMSE versus pilot count
% $N_{\rm p}$: (a)~dc01, and (b)~Denver. }
% \label{fig:pilot_budget}
% \end{figure*}

Fig.~\ref{fig:pilot_budget} further evaluates CE performance across different pilot budgets using a single proposed model trained at $N_{\rm p}=36$. Across all tested budgets on dc01 and through 72 pilots on Denver, the proposed method outperforms every baseline, demonstrating strong generalizability across pilot densities. Notably, compared with the classical sparse Bayesian baseline EM-BG-VAMP (black), Fig.~\ref{fig:pilot_budget} shows that the proposed geometry-guided estimator achieves a substantially wider margin under severely limited pilot budgets ($N_{\rm p}\le 54$), whereas EM-BG-VAMP slightly outperforms the proposed method on Denver when the pilot count reaches $N_{\rm p}=108$. This underscores the advantage of exploiting the geometry of the learned scene, when RF measurements alone are not adequately determined.

% \begin{figure*}[!tp]\centering
% \begin{minipage}[c]{.35\textwidth}\centering
%   {\footnotesize (a) HSR\par}
%   \includegraphics[width=0.8\linewidth]{figures/Fig10_cp_hsr.pdf}
% \end{minipage}\hfill%
% \begin{minipage}[c]{.35\textwidth}\centering
%   {\footnotesize (b) Denver\par}
%   \includegraphics[width=0.8\linewidth]{figures/Fig10_cp_denver.pdf}
% \end{minipage}\hfill%
% \begin{minipage}[c]{.16\textwidth}\centering
%   \includegraphics[width=\linewidth]{figures/fig10_legend.pdf}
% \end{minipage}\par
% \caption{CP NMSE versus the prediction period. }
% \label{fig:two_anchor_cp}
% \end{figure*}

\subsection{CP Performance}
\label{sec:cp_results}
The CP performance on HSR and Denver is shown in Fig.~\ref{fig:ce_cp_comparison}(a) and Fig.~\ref{fig:ce_cp_comparison}(b), where temporal baselines (solid curves) share the same proposed CE anchor estimates at pilot arrivals. Only the proposed GeoBayes-CR method performs strongly on both datasets:  Wiener filtering degrades markedly on Denver as prediction errors accumulate over the 28-symbol window (rising from $-10.7\,\text{dB}$ to $-2.7\,\text{dB}$), whereas PAD fails on HSR where rapid motion induces large Doppler phase rotations between pilot updates.

We further evaluate the same trained framework across varying pilot intervals from 1 to 5 slots in Fig.~\ref{fig:two_anchor_cp}, confirming its generalizability across prediction horizons. Across all intervals, the proposed predictor maintains the lowest NMSE in both scenes. In particular, on Denver, the performance gap over all competing baselines enlarges monotonically from $0.5\,\text{dB}$ at a 1-slot interval to $3.7\,\text{dB}$ at a 5-slot interval, highlighting the benefit of geometry-anchored, RF-refined Doppler modeling for long-horizontal CP.

\subsection{Ablation Study}
\label{sec:ablation}
\begin{table}[!tbp]\centering
\caption{Ablation Studies.}
\label{tab:integrated_ablation}
\renewcommand{\arraystretch}{1.14}
\scriptsize
\begin{tabular*}{\columnwidth}{@{\extracolsep{\fill}}lrr@{}}\hline\hline
\multicolumn{3}{@{}l@{}}{\rule{0pt}{2.4ex}\textit{(a) Frozen-model RF-weight interventions}}\\
Configuration & HSR NMSE & Denver NMSE\\\hline
Reference & 0.04358 & 0.08630\\
Prior scale weights only & 0.05906 & 0.33687\\
All prior state weights & 0.05997 & 0.44114\\\hline
\multicolumn{3}{@{}l@{}}{\rule{0pt}{2.4ex}\textit{(b) Initialization and full-model optimization}}\\
Random prior, trained & $0.07878\pm 0.00913$ & $0.08222\pm 0.00281$\\
Random prior, untrained & $0.30083\pm 0.00151$ & $0.09849\pm 0.00181$\\\hline
\end{tabular*}
\end{table}
Table~\ref{tab:integrated_ablation} evaluates the contribution of key design components to CE accuracy. In block~(a), replacing posterior beam-scale weights with their priors causes a clear NMSE degradation, particularly for Denvor, demonstrating the significance of RF measurement adaptation given relatively small training set. Fixing both scale and LoS states to their priors further amplifies the loss of channel recovery. In block~(b), geometry-guided initialization is shown critical in HSR, where random placement markedly degrades trained NMSE. This is understandable as the HSR scenario exhibits sharply changing channel condition, from LoS to NLoS with rich scattering (as shown in Fig. 2), and  hence, relies more on prior information to guide its propagation law. In contrast, in Denver, full-model optimization can compensate for random initialization, whereas the untrained random prior still incurs a clear degradation, attributing to its relative regular scene scenario. 

\section{Conclusion}
\label{sec:cons}
GeoBayes-CR exploits the scattering geometry shared across nearby UE locations to learn a multipath prior for wideband CE and CP under high mobility.
For CE, Bayesian updates of the LoS probability and per-beam power scales adapt the non-coherent delay-beam power prior to the current pilot observations.
For CP, the same geometry and UE motion provide path-wise Doppler references that defines a temporal covariance for predicting the coherent superposition of unresolved paths without recursive extrapolation. Evaluations across three diverse datasets verifies the effectiveness of GeoBayes-CR under even $350$ km/h scenario with rich scattering, and show the generalization across different pilot patterns and prediction period. Future work may explore computational optimization for efficient deployment, compression to reduce model size, and the incorporation of readily available RGB images.

\appendices
\section{Spatial Parameterization and Initialization}
\label{sec:rendering_parameterization}
In our implementation, each Gaussian primitive models one 1B NLoS branch and two IP NLoS branches, whose scattering integrals are approximated using four shared quadrature nodes. This appendix details the parameterization, learnable coefficients, and initialization of the Gaussian primitive representation.  
\subsubsection{IP parameterization.} \label{sec:rendering_parameterization_IP_para}Let $D_{\ell i}$ denote the UE-to-center distance. The five-dimensional feature vector $\vb h_{\ell i}\in\R^5$ encodes the UE position relative to the primitive center as $\vb h_{\ell i}=[1,(\vb u_\ell-\vb c_i)^{\TT}/D_{\ell i},\frac15\operatorname{clip}(\log(D_{\ell i}/(100\,\mathrm m)),-5,5)]^{\TT}$. Its entries comprise a constant, three direction components, and a normalized log-distance.

Each Gaussian primitive has two IP branches, indexed by $j\in\{1,2\}$. Let $\vb w_{ij}^{\tau}\in\R^5$ and $\mb W_{ij}^{\rm rot}\in\R^{3\times5}$ denote the learned excess-delay and rotation coefficients, respectively, with intercepts incorporated through the constant feature. The excess delay is parameterized as $\Delta\tau_{\ell i}^{{\rm IP}_j}=\tau_{\max}\sigm((\vb w_{ij}^{\tau})^{\TT}\vb h_{\ell i})$, where $\sigm(x)=(1+e^{-x})^{-1}$ is the logistic function and $\tau_{\max}$ is a prescribed upper bound. The rotation vector $\vb\omega_{\ell i}^{{\rm IP}_j}\in\R^3$ is computed as $\vb\omega_{\ell i}^{{\rm IP}_j}=(\pi/\sqrt{3})\tanh(\mb W_{ij}^{\rm rot}\vb h_{\ell i})$, with $\tanh$ applied elementwise. The corresponding rotation matrix is $\mb R_{\ell i}^{{\rm IP}_j}=\exp([\vb\omega_{\ell i}^{{\rm IP}_j}]_\times)$, where $[\vb\omega]_\times$ denotes the skew-symmetric cross-product matrix associated with $\vb\omega$, and $\exp$ denotes the matrix exponential. We use $\tau_{\max}=\tau_{\max}\approx4166.67\,\mathrm{ns}$ for HSR and Denver, and $\tau_{\max}=1280\,\mathrm{ns}$ for dc01. The mapping coefficients are shared across links and the four nodes within each branch.

\subsubsection{Power Response Parameterization}\label{sec:rendering_parameterization_power_para}

\emph{Power scales and branch strengths.} For each BS panel, the fixed calibration factor $U_\beta$ is the geometric mean of the reference-to-rendered channel energy ratios at initialization, computed over training links. The overall power scale is parameterized as $C_\beta=U_\beta e^{a_\beta}$, where $a_\beta$ is a trainable scalar initialized to zero and shared across all links and propagation branches associated with panel $\beta$. 

\emph{Distance correction.} Let $\vb v_{\ell i}\in\R^2$ collect the center-to-UE and center-to-BS log-distances relative to $100\,\mathrm m$. The distance-dependent log-power correction is parameterized as $f_{\ell i}^{q,{\rm dist}}=20\tanh\!\bigl((\vb w_i^{q,{\rm dist}})^{\TT}(\vb v_{\ell i}-\bar{\vb v}_i)/20\bigr)$, where $\bar{\vb v}_i$ is the fixed feature mean over training links at the initial geometry, shared across branches. Each branch has two trainable coefficients $\vb w_i^{q,{\rm dist}}\in\R^2$, initialized to zero and shared across links and quadrature nodes. The distance features exclude the IP excess path length.

\emph{Angular response.} Let $\vb d_{\rm in}=\vb d_{\ell i}^{q,{\rm in}}(\vb z)$ and $\vb d_{\rm out}=\vb d_{\ell i}^{\rm out}(\vb z)$ denote the incident and outgoing unit directions at $\vb q_i(\vb z)$. The eight-dimensional angular feature vector is $\vb\phi_{\ell i}^q(\vb z)=[\vb d_{\rm in}^{\TT},\vb d_{\rm out}^{\TT},c_{\rm n},\vb d_{\rm in}^{\TT}\vb d_{\rm out}]^{\TT}$, where $c_{\rm n}=(\vb n_i^{\TT}\vb d_{\rm in})(\vb n_i^{\TT}\vb d_{\rm out})$ measures same-side compatibility relative to the tangent plane. The angular log-response is $\rho_{\ell i}^{q,{\rm ang}}(\vb z)=\log\sigm(c_{\rm n}/0.02)+20\tanh\!\bigl((\vb\theta_i^{\rm ang})^{\TT}[\vb\phi_{\ell i}^q(\vb z)-\bar{\vb\phi}_i]/20\bigr)$, combining a soft same-side preference with a learned angular residual. The reference $\bar{\vb\phi}_i$ is computed once by uniformly averaging these eight features over training links, branches, and quadrature nodes at the initial geometry. The coefficients $\vb\theta_i^{\rm ang}\in\R^8$ are shared across links and NLoS branches, and initialized to zero except for the coefficient of $c_{\rm n}$, which is set to $0.3$. Their deviation from initialization is regularized once per NLoS branch.

\emph{Activation.} The nine-dimensional position feature vector $\vb\psi_\ell(\vb c)$ contains a constant, followed by the direction and scaled log-distance from $\vb c$ to the UE, and the corresponding quantities for the BS. The log-distances use the same scaling as the distance correction. The fixed binary indicator $v_{\ell i}^q$ describes visibility at the initial geometry: it equals one when at least two quadrature nodes have both segments visible for 1B, or the final segment visible for IP. The activation is parameterized as $\pi_{\ell i}^q=\sigm\!\bigl(\operatorname{logit}(0.1+0.8v_{\ell i}^q)+(\vb w_i^{q,{\rm vis}})^{\TT}\vb\psi_\ell(\vb c_i)\bigr)$. Each branch has its own coefficients $\vb w_i^{q,{\rm vis}}\in\R^9$, initialized to zero and shared across links and quadrature nodes. The position features use the current primitive center without mean centering.

\emph{LoS activation and power correction.} The LoS position features are evaluated at the BS location as $\vb\psi_\ell^{\rm L}=\vb\psi_\ell(\vb r_\ell^{\rm BS})$. Using the fixed initial direct-segment visibility $v_\ell^{\rm L}$, the LoS presence probability is $\pi_\ell^{\rm L,pri}=\sigm\!\bigl(\operatorname{logit}(0.1+0.8v_\ell^{\rm L})+(\vb w_\beta^{{\rm L},{\rm vis}})^{\TT}\vb\psi_\ell^{\rm L}\bigr)$, and the log-power correction is $f_\ell^{\rm L}=20\tanh\!\bigl((\vb w_\beta^{{\rm L},{\rm pow}})^{\TT}\vb\psi_\ell^{\rm L}/20\bigr)$. The two coefficient vectors $\vb w_\beta^{{\rm L},{\rm vis}},\vb w_\beta^{{\rm L},{\rm pow}}\in\R^9$ are initialized to zero and shared across links associated with panel $\beta$.

\subsubsection{Instantaneous RF Adaptation}\label{sec:rendering_parameterization_RF_para} \emph{Beam-scale prior.} The prior is defined on 13 fixed scales $v_j=e^{g_j}$, with $g_j\in\{-12,-10,\ldots,12\}$. Its trainable parameters are the log-scale width $h_{\rm v}\in[0.5,4]$ and the mixture weight $m_{\rm v}\in[0,0.99]$ of an atom at unit scale. Both are shared across the scene and initialized to $4$ and $0$, respectively. The prior probability is $q^{\rm pri}(v_j)=(1-m_{\rm v})\frac{\exp[-g_j^2/(2h_{\rm v}^2)-g_j/2]}{\sum_k\exp[-g_k^2/(2h_{\rm v}^2)-g_k/2]}+m_{\rm v}\mathbf1_{\{g_j=0\}}$. This parameterization ensures normalization and unit mean.

\section{Doppler Refine Networks}
\label{sec:temporal_details}
For each LoS or primitive group $h$, the input
$\vb e_h\in\R^{24}$ contains 11 geometry features
(UE direction, unit velocity, effective incident direction,
log-distance, and excess-length-to-distance ratio),
six RF features, and seven context features.
The RF features comprise the clipped and rescaled
$\log(P_h^+/P_h^-)$,
$\operatorname{Re}c_h^{\rm RF}$,
$\operatorname{Im}c_h^{\rm RF}$,
$|c_h^{\rm RF}|$, and two log pilot-to-noise power ratios.
Here, $P_h^a$ and $U_h^a$ are the CE powers and marginal
variances averaged using normalized rendered-power weights,
and $c_h^{\rm RF}$ is the corresponding normalized inter-packet
coherence after geometric phase compensation.
The context features comprise four branch-type indicators,
the log group fraction of rendered energy,
$\pi_\ell^{\rm L,pos}$, and the reliability
$\zeta_h=\sqrt{
\frac{P_h^-}{P_h^-+U_h^-+\epsilon}
\frac{P_h^+}{P_h^++U_h^++\epsilon}}$,
with $\epsilon>0$.
Geometry uses the BS reference for LoS and the primitive
center otherwise, with zero excess length for LoS and 1B.

The shared multilayer perceptron has two 32-unit hidden layers
with $\tanh$ activations and branch-specific linear output heads.
It outputs $\vb o_{\ell i}^{\rm 1B}\in\R^2$ for 1B and
scalars $o_\ell^{\rm L}$ and $o_{\ell i}^{{\rm IP}_j}$
for LoS and IP, respectively.
The output heads are initialized to zero, giving zero
initial Doppler corrections.

With $f_{\max}=\|\vb v_\ell\|/\lambda_{\rm c}$ and the
corresponding group reliabilities, the scalar corrections are
$\delta f_\ell^{\rm L}
=f_{\max}\zeta_\ell^{\rm L}\tanh(o_\ell^{\rm L})$
and
$\delta f_{\ell i}^{{\rm IP}_j}(\vb z)
=f_{\max}\zeta_{\ell i}^{{\rm IP}_j}
\tanh(o_{\ell i}^{{\rm IP}_j})$.
For 1B, let $\mb E_{\ell i}\in\R^{3\times2}$ be an
orthonormal basis perpendicular to $\vb u_\ell-\vb c_i$.
The rotation
$\mb Q_{\ell i}^{\rm 1B}
=\exp\!\left(
[\frac{\pi}{6\sqrt{2}}\zeta_{\ell i}^{\rm 1B}
\mb E_{\ell i}\tanh(\vb o_{\ell i}^{\rm 1B})]_\times
\right)$
gives
$\delta f_{\ell i}^{\rm 1B}(\vb z)
=-\vb v_\ell^{\TT}(\mb Q_{\ell i}^{\rm 1B}-\mb I)
\vb d_{\ell i}^{{\rm 1B},{\rm in}}(\vb z)/\lambda_{\rm c}$,
using the rotation notation in
Appendix~\ref{sec:rendering_parameterization}.

\bibliographystyle{IEEEtran}
\bibliography{references}
\end{document}